\documentclass[aps,prb,reprint,superscriptaddress,longbibliography]{revtex4-2}

\usepackage[T1]{fontenc}
\usepackage[utf8]{inputenc}
\usepackage{amsmath,amssymb,bm}
\usepackage{graphicx}
\usepackage{booktabs}
\usepackage{siunitx}
\usepackage{xcolor}
\usepackage{microtype}
\usepackage[colorlinks=true,allcolors=blue]{hyperref}

\newcommand{\ket}[1]{\lvert #1\rangle}
\newcommand{\bra}[1]{\langle #1\rvert}
\newcommand{\proj}[1]{\ket{#1}\!\bra{#1}}
\newcommand{\fss}{\Delta_{\mathrm{FSS}}}
\newcommand{\xzero}{X^{0}}
\newcommand{\xminus}{X^{-}}
\newcommand{\pperp}{P_{1}^{\perp}}

\begin{document}

\title{Brightness and purity optimization in resonantly driven neutral-exciton sources}

\author{Rayah H. Alhandhal}
\email{rhhalhandhal@hotmail.com}
\affiliation{School of Physics and Astronomy, University of Glasgow, Glasgow G12 8QQ, United Kingdom}

\author{Adetunmise C. Dada}
\email{Adetunmise.Dada@glasgow.ac.uk}
\affiliation{School of Physics and Astronomy, University of Glasgow, Glasgow G12 8QQ, United Kingdom}

\date{30 December 2026}

\begin{abstract}
Resonant excitation of a neutral quantum dot creates a coherent superposition of its fine-structure-split bright excitons, delaying pump-orthogonal fluorescence relative to the excitation pulse. Here, we use a number-resolved master-equation model to identify the operating window in which this polarization dynamics preserves brightness while suppressing multiphoton emission caused by re-excitation, and to compare neutral and charged excitons using equivalent optical resources. The useful regime requires a pulse broad enough to excite both bright-exciton transitions coherently and fine-structure evolution fast enough to rotate the exciton into the collection polarization before radiative decay. A comparison of pulse shapes and durations identifies a $\sim$10 ps Gaussian as the lowest-excitation choice meeting the brightness and purity targets for a lifetime-limited $\sim$$0.8$ ns emitter. Relative to the one-half attenuation resulting from cross-polarised collection, this FSS-assisted selection preserves essentially the same single-photon output while suppressing the multiphoton probability by more than two orders of magnitude. A passive four-detector BB84 calculation shows that this improvement reduces both potentially insecure multiphoton emissions and events with no unique detector outcome. At 30 dB downstream loss, the filtered neutral-exciton source provides over an order of magnitude more potentially usable BB84 events than an equal-field trion. These results establish quantitative design rules for optimizing the brightness and multiphoton purity of FSS-filtered neutral-exciton sources, complementing the higher Hong--Ou--Mandel indistinguishability already demonstrated for this platform.
\end{abstract}

\maketitle

\section{Introduction}

Semiconductor quantum dots are among the most advanced solid-state sources of triggered single photons. Resonant preparation has enabled devices combining high extraction efficiency, low multiphoton probability, and near-unity photon indistinguishability \cite{He2013,Somaschi2016,Ding2016,Senellart2017}. In a practical source, however, the resonant pulse and the emitted photon occupy the same spectral band. Crossed polarizers are therefore widely used to reject the excitation laser, at the cost of making the measured brightness depend on the polarization dynamics of the emitter and not only on its excitation probability.

This distinction is particularly important for the neutral exciton $\xzero$. Its two linearly polarized bright states form a V-type system split by the anisotropic electron--hole exchange interaction. Coherent interference between these transitions has been observed in polarization-resolved spectroscopy and time-resolved resonance fluorescence \cite{Chen2017,Dada2017}. Fine-structure splitting (FSS) is most often regarded as a liability because it provides which-path information in the biexciton--exciton cascade, e.g., in entangled photon generation~\cite{Benson2000,Stevenson2006,Trotta2014}. For resonant single-exciton generation, however, the same splitting causes the optically prepared pseudospin to precess. Fluorescence can consequently rotate away from the pump polarization before recombination. Previous work has shown that cross-polarized neutral-exciton emission is delayed relative to the excitation pulse and can suppress collected re-excitation compared with a trion as the pulse duration increases \cite{Ollivier2021HOM}.
While this highlights the role of pulse duration, the quantitative challenge of turning this mechanism into a rule for single-photon source design remains outstanding: which combination of excitation pulse bandwidth, fine-structure splitting (FSS), and exciton lifetime produces the brightest post-analyser single-photon output while keeping the multiphoton probability below a specified threshold?

Here we solve this problem by optimizing brightness and multiphoton purity together, using the complete photon-number distribution while accounting for the different laser strengths needed to excite neutral and charged excitons, and distinguishing comparisons made with the same incident pulse from those made with the same effective pulse area at the transition. We identify a distinct FSS sweet spot and map the transferable bandwidth--splitting--lifetime window in which both exciton branches are prepared coherently and the exciton evolves into the collection polarization before radiative decay. We then test how much the optimized photon-number distribution provides an advantage in a concrete quantum-information task. As a result, we arrive at a practical prescription for choosing both the pulse and the FSS to maximize usable single-photon output, rather than optimizing brightness or \(g^{(2)}\) in isolation. These requirements involve three timescales---the Gaussian field-envelope width $\sigma$, the inverse fine-structure angular frequency $\hbar/\fss$, and the radiative lifetime $T_1$. For comparisons between pulse shapes we additionally quote the intensity full width at half maximum (FWHM), $\tau_{\rm FWHM}=2\sqrt{\ln2}\,\sigma$ for a Gaussian. Pulsed excitation also makes a mean emitted intensity insufficient: decay during the pulse permits re-excitation, so the exactly-one-photon probability and pulsed $g^{(2)}(0)$ must be calculated from the complete photon-number distribution \cite{Hanschke2018,Gustin2018,Gustin2020}.

A second question is whether $\xzero$ or a charged exciton such as $\xminus$ is intrinsically preferable. A charged trion has no electron--hole exchange splitting, but a linearly polarized field contains only a $1/\sqrt{2}$ amplitude in either circular transition. Conversely, a circular trion photon has a one-half intensity projection onto any crossed linear analyzer. Comparisons made at equal effective transition area and at equal incident pulse energy therefore answer different questions. The resident carrier also introduces spin and nuclear-field physics not present for an empty-dot ground state \cite{Malein2016}. Recent cavity calculations have shown that whether the neutral exciton or charged trion performs better depends on the polarization-selective photonic environment~\cite{Wang2019,Vannucci2026}; here we isolate the complementary free-space preparation and analyzer problem.

We separately sweep Gaussian and square pulses over pulse width and area, and across the intrinsic \(T_1\) and \(T_2\) timescales, to establish a pulse-only brightness–purity design rule. For a lifetime-limited emitter with \(T_1=0.8\) ns, this identifies the 10 ps Gaussian as the lowest-excitation pulse meeting the required brightness and multiphoton-purity thresholds. We develop a number-resolved model that treats intrinsic and analyzer-detected photons with the same counting formalism. The contribution is a dimensionless design map for the established FSS-assisted filtering mechanism, together with explicit neutral--charged resource conventions, radiative and imperfection boundaries, and a pulse-only brightness--multiphoton--drive optimization. We finally propagate the exact photon-number distributions first into a source-isolated BB84 bound and then through an explicit passive receiver: a 50:50 non-polarizing beamsplitter feeds fixed horizontal/vertical $(H/V)$ and diagonal/antidiagonal $(D/A)$ analyzer arms, and all four threshold-detector click channels are retained.

\section{Model and source metrics}

\subsection{Driven neutral-exciton V system}

The neutral-exciton basis is $\{\ket{g},\ket{H},\ket{V}\}$, where $\ket{H}$ and $\ket{V}$ are the orthogonal bright eigenstates. The laser is centred at their mean transition frequency. In the rotating-wave approximation~\cite{CohenTannoudji1992,Fox2006},
\begin{align}
 \frac{H_0(t)}{\hbar}={}&\frac{\delta}{2}\left(\proj{H}-\proj{V}\right) \nonumber\\
 &+\frac{\Omega(t)}{2}\left[\left(\cos\theta\ket{H}+\sin\theta\ket{V}\right)\bra{g}+\mathrm{H.c.}\right],
 \label{eq:hx0}
\end{align}
where $\delta=\fss/\hbar$, $\theta$ is the angle between the pump and the $H$ axis, and $\Omega(t)$ is the Rabi frequency of the incident field. We use $\theta=45^\circ$ unless stated otherwise. The field envelope is Gaussian,
\begin{equation}
 \Omega(t)=\frac{\Theta}{\sqrt{2\pi}\sigma}
 \exp\!\left[-\frac{(t-t_0)^2}{2\sigma^2}\right],
 \label{eq:pulse}
\end{equation}
where $\sigma$ is the Gaussian RMS field-envelope width and $\Theta=\int\Omega(t)dt$ is the dimensionless incident pulse area. The established operating point is therefore quoted as a \SI{10}{ps} Gaussian pulse. Its intensity FWHM is $\tau_{\rm FWHM}=2\sqrt{\ln2}\,\sigma=\SI{16.651}{ps}$. We use $\sigma$ for Gaussian-only results and the intensity FWHM for comparisons between different pulse shapes.

For equal radiative rates, we define the radiative Lindblad operators as $L_H=\sqrt{\Gamma}\ket{g}\bra{H}$ and $L_V=\sqrt{\Gamma}\ket{g}\bra{V}$, with $\Gamma=1/T_1$. Pure dephasing is represented by the common-manifold collapse operator~\cite{BreuerPetruccione2002,NazirMcCutcheon2016}
\begin{equation}
 L_\phi=\sqrt{2\gamma^*}\left(\proj{H}+\proj{V}\right),
\end{equation}
which dephases each optical coherence at rate $\gamma^*$ without directly destroying the $H$--$V$ pseudospin. We quote $T_2^{-1}=(2T_1)^{-1}+\gamma^*$~\cite{Fox2006,NazirMcCutcheon2016}.
The density operator obeys the Gorini--Kossakowski--Sudarshan--Lindblad master equation~\cite{Gorini1976,Lindblad1976,BreuerPetruccione2002},
\begin{align}
 \dot\rho&=-\frac{i}{\hbar}[H_0(t),\rho]+\sum_j\mathcal D[L_j]\rho,\\
 \mathcal D[L]\rho&=L\rho L^\dagger-\frac12\{L^\dagger L,\rho\}.
 \label{eq:master}
\end{align}

The pump-selected bright and crossed states are
\begin{align}
 \ket{B}&=\cos\theta\ket{H}+\sin\theta\ket{V},\\
 \ket{D}&=-\sin\theta\ket{H}+\cos\theta\ket{V}.
 \label{eq:bd}
\end{align}
At zero FSS, $\ket{D}$ is dark to the drive and the $\ket{g}$--$\ket{B}$ subspace is exactly a two-level system. Finite FSS couples the bright and crossed bases through their relative phase.

\subsection{Number-resolved detection}

We resolve the density matrix by the number of photons recorded in a specified detection channel. If jump $j$ is detected with probability $\eta_j$, the blocks $\rho^{(n)}$ obey~\cite{Carmichael1993,PlenioKnight1998}
\begin{align}
 \dot\rho^{(n)}={}&-\frac{i}{\hbar}[H_0,\rho^{(n)}]
 -\frac12\sum_j\{L_j^\dagger L_j,\rho^{(n)}\}\nonumber\\
 &+\sum_j(1-\eta_j)L_j\rho^{(n)}L_j^\dagger\nonumber\\
 &+\sum_j\eta_j L_j\rho^{(n-1)}L_j^\dagger .
 \label{eq:numberresolved}
\end{align}
At the end of the finite collection window, $P_n=\operatorname{Tr}\rho^{(n)}$. The pulsed zero-delay correlation is the normalized second factorial moment of this distribution~\cite{MandelWolf1995,Fox2006},
\begin{equation}
 g_{\mathrm p}^{(2)}(0)=
 \frac{\sum_n n(n-1)P_n}{\left(\sum_n nP_n\right)^2}.
 \label{eq:g2}
\end{equation}
Throughout, ``brightness'' denotes the probability of exactly one photon in the stated channel per excitation cycle, after the modeled polarization analyzer where applicable, but before any additional extraction, collection, or transmission loss, excluding any $\beta$ factor or first-lens extraction efficiency.
Note that Equation~\eqref{eq:g2} is a pulse-integrated peak-area quantity.
For a complete excitation cycle $\mathcal C$ and normally ordered two-time correlation $G^{(2)}(t,t')$, photon counting gives~\cite{MandelWolf1995,Fox2006}
\begin{align}
 A_0&=\int_{\mathcal C}dt\int_{\mathcal C}dt'\,G^{(2)}(t,t')
 =\langle N(N-1)\rangle,\\
 A_{\rm side}&=\langle N\rangle^2,
 \label{eq:peakareas}
\end{align}
for independent successive pulses. Hence $g_{\rm p}^{(2)}(0)=A_0/A_{\rm side}$ is exactly Eq.~\eqref{eq:g2}. The number-resolved propagation evaluates the complete double integral without choosing a detector-time bin. In an experimental histogram, the corresponding estimator would be the central peak area integrated between the midpoints to the neighbouring repetition peaks, divided by the mean area of identically sized side-peak windows after the same background treatment.

We retain $P_0$ through $P_5$ and propagate from before the pulse until $20$ radiative lifetimes after it. The intrinsic calculation counts both radiative channels. For a crossed analyzer with co-polarized intensity extinction $\epsilon$, we use the equivalent collapse basis
\begin{align}
 L_B&=\sqrt{\Gamma}\ket{g}\bra{B},&\eta_B&=\epsilon,\\
 L_D&=\sqrt{\Gamma}\ket{g}\bra{D},&\eta_D&=1.
 \label{eq:analyzerjumps}
\end{align}
Here $\eta_B$ is the probability that a photon emitted by the pump-parallel bright component passes the crossed analyzer, whereas $\eta_D$ is the corresponding probability for the orthogonal component. Thus $\eta_B=\epsilon$ represents residual co-polarized leakage and $\eta_D=1$ the transmitted crossed component. This construction preserves the unconditional master equation while assigning each emitted photon to the measured channel~\cite{BornWolf1999,Carmichael1993,PlenioKnight1998}. We use $g_{\mathrm p}^{(2)}(0)$ to denote the pulsed second-order correlation of the total emitted fluorescence and $g_{\perp}^{(2)}(0)$ to denote that of the fluorescence transmitted through the crossed polarizer. Both quantities are evaluated using Eq.~\eqref{eq:g2}, with the photon-number distribution appropriate to each detection channel.
Let $P_k^{\rm src}$ denote the probability of counting exactly $k$ photons from the source in one excitation cycle before adding the laser background. Assuming an independent Poissonian leaked-laser background with mean photon number $\mu_{\rm bg}$, the detected photon-number distribution is given by the convolution
\begin{equation}
 P_n^{\rm det}=\sum_{k=0}^{n}P_k^{\rm src}
 e^{-\mu_{\rm bg}}\frac{\mu_{\rm bg}^{n-k}}{(n-k)!}.
 \label{eq:poisson}
\end{equation}

The coherent $B/D$ collapse basis assumes broadband polarization detection, i.e., the collection optics and detector do not spectrally resolve the two FSS eigenlines. Spectrally resolving the doublet would reveal which eigenstate emitted and would require frequency-resolved counting rather than Eq.~\eqref{eq:analyzerjumps}.

\subsection{Charged-trion comparison and resource conventions}

The charged model contains resident-spin ground states $\ket{g_+},\ket{g_-}$ and trions $\ket{T_+},\ket{T_-}$. A linearly polarized incident field drives the two circular transitions with amplitude $\Omega/\sqrt{2}$~\cite{Warburton2013,BornWolf1999},
\begin{equation}
 \frac{H_-(t)}{\hbar}=\frac{H_N}{\hbar}+\frac{\Omega(t)}{2\sqrt{2}}
 \left(\ket{T_+}\bra{g_+}+\ket{T_-}\bra{g_-}+\mathrm{H.c.}\right),
 \label{eq:trion}
\end{equation}
and each trion decays to its corresponding ground spin. The optional quasi-static Overhauser Hamiltonian is~\cite{Urbaszek2013}
\begin{equation}
 \frac{H_N}{\hbar}=\frac12\bm b_N\cdot\bm\sigma_g.
\end{equation}
The calculation of the trion evolution starts from the incoherent ground-spin mixture $(\proj{g_+}+\proj{g_-})/2$. Because either circular photon has equal intensity in two orthogonal linear analyzers, the crossed detection efficiency of each radiative jump is $(1+\epsilon)/2$~\cite{BornWolf1999}.

We compare the neutral and charged cases using a common control-area coordinate $\Theta_c$. Pulse area is an amplitude quantity: $\Theta_{\rm inc}=\int dt\,\Omega_{\rm inc}(t)$ is the area of the incident-field Rabi-frequency envelope, whereas $\Theta_{\rm eff}=\int dt\,\Omega_{\rm eff}(t)$ is the actual Rabi area seen by the optically addressed transition. Thus $\Theta_{\rm eff}$, rather than optical intensity, sets the resonant rotation angle. For $\xzero$, the incident field couples to the pump-selected bright superposition with $\Theta_{\rm inc}=\Theta_{\rm eff}=\Theta_c$. In the \emph{equal-incident-field} convention, the trion is driven by the same incident envelope, $\Theta_{\rm inc}=\Theta_c$; because a linear field has only $1/\sqrt{2}$ of its field amplitude in the selected circular component, each trion transition experiences $\Theta_{\rm eff}=\Theta_c/\sqrt{2}$. In the \emph{equal-transition-area} convention, the actual Rabi area at the selected transition is instead matched, $\Theta_{\rm eff}=\Theta_c$, which requires $\Theta_{\rm inc}=\sqrt{2}\Theta_c$ for the trion. At fixed pulse shape and width, the incident Rabi fluence scales as $\int dt\,|\Omega_{\rm inc}(t)|^2\propto\Theta_{\rm inc}^2$; the $\sqrt{2}$ increase in incident field amplitude therefore requires twice the incident fluence, with the factor arising from the linear-to-circular polarization projection.

\subsection{Pulse optimization and BB84 source benchmark}

We first investigate pulse control by setting $\fss=0$. The laser-selected neutral bright state then reduces exactly to a two-level system. Gaussian pulses are used as the standard pulse family while square pulses provide a comparison. Across the pulse families we match the incident area and the intensity FWHM $\tau_{\rm FWHM}$, and separately record the peak Rabi frequency and integrated Rabi fluence $\int dt\,|\Omega(t)|^2$. The relevant dimensionless pulse-only coordinates are $\tau_{\rm FWHM}/T_1$ and $\tau_{\rm FWHM}/T_2$. Because a shorter pulse reduces radiative re-excitation while demanding greater peak drive, there is no universal finite ``best width'' without a purity or drive constraint. We therefore define
\begin{equation}
 P_1^\star(g_{\rm lim}^{(2)})=
 \max_{s,\Theta,\tau_{\rm FWHM}} P_1
 \quad\text{subject to}\quad g_{\rm p}^{(2)}(0)\leq g_{\rm lim}^{(2)},
 \label{eq:pulseopt}
\end{equation}
where $s$ labels the pulse family and $g_{\rm lim}^{(2)}$ is the upper limit on the pulse-integrated zero-delay correlation $g_{\rm p}^{(2)}(0)$. We set $g_{\rm lim}^{(2)}=0.01$ for the main comparison. In the ideal radiative model, Eq.~\eqref{eq:pulseopt} favours shorter pulses, which simultaneously increase brightness and suppress re-excitation. However, at fixed pulse area and shape, shorter pulses require more excitation energy. We therefore seek the minimum incident pulse energy required to achieve a prescribed brightness and single-photon purity. To this end, we define the Rabi fluence $\Phi_\Omega=\int dt\,|\Omega(t)|^2$ and solve
\begin{equation}
 \begin{aligned}
  \Phi_\Omega^\star&=\min_{s,\Theta,\tau_{\rm FWHM}}\Phi_\Omega,\\
  &\text{subject to }P_1\geq P_{\rm tar},\quad
  g_{\rm p}^{(2)}(0)\leq g_{\rm lim}^{(2)}.
 \end{aligned}
 \label{eq:resourceopt}
\end{equation}
Here $P_{\rm tar}$ is the minimum required value of $P_1$, the probability of emitting exactly one photon per excitation pulse. In the main comparison, we set $P_{\rm tar}=0.995$ and $g_{\rm lim}^{(2)}=0.01$. To see how the choice of pulse depends on the required brightness, we repeat the optimization with $P_{\rm tar}=0.99$.

For a square pulse of incident area $\Theta$ and duration $\tau_{\rm FWHM}$, the Rabi frequency is constant at $\Theta/\tau_{\rm FWHM}$ during the pulse and zero otherwise. Integrating $|\Omega(t)|^2$ over time for the Gaussian pulse in Eq.~\eqref{eq:pulse} and the square pulse gives the respective Rabi fluences
\begin{equation}
 \Phi_\Omega^{\rm G}=\frac{\Theta^2}{2\sqrt{\pi}\sigma},
 \qquad
 \Phi_\Omega^{\rm S}=\frac{\Theta^2}{\tau_{\rm FWHM}}.
 \label{eq:fluence}
\end{equation}
For fixed dipole coupling and optical mode geometry, the Rabi fluence is proportional to the incident pulse energy. For either pulse shape, halving the pulse width at fixed $\Theta$ therefore doubles the required incident energy.

To connect the exact photon-number statistics to a task without assuming interference between successive photons, we consider polarization-encoded BB84 \cite{Bennett1984}. The crossed analyzer and its rejected port are both inside Alice's trusted transmitter and are inaccessible to the eavesdropper, Eve. We assume that the global optical phase of the light transmitted by the analyzer is uniformly distributed over $[0,2\pi)$ and independent from one excitation cycle to the next. Alice uses an ideal polarization modulator to encode one of the four BB84 states $H$, $V$, $D$, or $A$. The temporal and spectral mode is assumed to be independent of the encoded basis. Let $P_n$ denote the probability that exactly $n$ photons pass through the analyzer in one excitation cycle. We track the total probability of six or more photons, $P_{n{\scriptscriptstyle\geq 6}}$, separately. The probability of a multiphoton pulse is then
\begin{equation}
 p_{\rm m}=\sum_{n=2}^{5}P_n+P_{n{\scriptscriptstyle\geq 6}}.
\end{equation}
Let $\eta$ denote the probability that a photon leaving Alice's transmitter reaches Bob's receiver through the optical channel. If the photons are transmitted independently, the probability that none of the $n$ photons in a pulse reaches Bob is $(1-\eta)^n$. Assuming unit detection efficiency, no detector noise and error-free polarization encoding, we obtain the following lower bound on the probability that Bob registers at least one click per pulse
\begin{equation}
 \begin{aligned}
 p_{\rm click}(\eta)={}&\sum_{n=1}^{5}P_n\left[1-(1-\eta)^n\right]\\
 &+P_{n{\scriptscriptstyle\geq 6}}\left[1-(1-\eta)^6\right].
 \end{aligned}
 \label{eq:qkdclick}
\end{equation}
For pulses containing six or more photons, we use the click probability for exactly six photons in Eq.~\eqref{eq:qkdclick}. This gives a lower bound because the probability of at least one click cannot decrease as the photon number increases.

When Alice emits two or more photons, Eve could keep one photon, forward the others to Bob and measure the stored photon once Alice announces the basis. We therefore treat every multiphoton pulse as \emph{tagged}, meaning that we assume Eve knows any sifted bit arising from that pulse~\cite{Gottesman2004,Morrison2023,Waks2002Security}. Such pulses can produce clicks at Bob's receiver but contribute no secret bits in our calculation. To see why we subtract the full emission probability $p_{\rm m}$, consider the fraction of excitation cycles in which Bob registers at least one click. In the asymptotic limit of infinitely many pulses, this fraction is at least $p_{\rm click}(\eta)$ by Eq.~\eqref{eq:qkdclick}. Each multiphoton pulse can account for at most one such cycle. Even if every multiphoton pulse produces a click, the fraction of all cycles with a tagged detection can therefore be at most $p_{\rm m}$. Since vacuum pulses produce no clicks in this model, at least $[p_{\rm click}(\eta)-p_{\rm m}]_+$ of all cycles yield a single-photon detection.

In unbiased BB84, Alice and Bob each choose independently between the $\{H,V\}$ and $\{D,A\}$ polarization bases with equal probability. Since the loss is independent of the basis, half of the single-photon detections survive basis sifting on average. In the absence of bit and phase errors, the asymptotic BB84 tagging bound yields one secret bit per untagged sifted bit~\cite{Gottesman2004}. Multiplying the lower bound on the single-photon detection probability by the probability of a basis match therefore gives the zero-error limit of Eq.~(2) of Ref.~\cite{Morrison2023}.

Let $L$ denote the optical loss in decibels between Alice's transmitter and Bob's receiver. By definition, $L=-10\log_{10}\eta$, so the probability that a photon reaches Bob is $\eta=10^{-L/10}$. For example, a loss of \SI{30}{dB} means that, on average, one photon in a thousand reaches Bob. For each value of $L$, we evaluate the click probability $p_{\rm click}(\eta)$ in Eq.~\eqref{eq:qkdclick} at the corresponding transmission probability $\eta$. The lower bound on the average number of secret bits per excitation pulse is then
\begin{equation}
 S_0(L)=\frac12\left[p_{\rm click}(\eta)-p_{\rm m}\right]_+,\qquad \eta=10^{-L/10},
 \label{eq:qkdkey}
\end{equation}
where $[z]_+=\max(z,0)$. The bound is zero if multiphoton pulses alone could account for all of Bob's detections.

At zero loss, $L=0$ and hence $\eta=1$. Bob then registers a click for every pulse containing at least one photon. A pulse contains either exactly one photon with probability $P_1$, two or more photons with probability $p_{\rm m}$, or no photons with probability $P_0$. Thus $p_{\rm click}(1)=1-P_0=P_1+p_{\rm m}$. Substituting into Eq.~\eqref{eq:qkdkey} gives
\[
 S_0(0)=\frac12\left[(P_1+p_{\rm m})-p_{\rm m}\right]=\frac{P_1}{2}.
\]
Subtracting $p_{\rm m}$ leaves only the single-photon pulses, half of which survive basis sifting on average.

Alice could reduce the probability of sending two or more photons in a pulse by attenuating the light inside her transmitter before it enters the optical channel. In our calculation, Alice sends the light transmitted by her crossed polarization analyzer into the optical channel without further attenuation. As the channel loss increases, Bob's probability of registering a click decreases, while the probability $p_{\rm m}$ that Alice sends a multiphoton pulse remains fixed. The lower bound in Eq.~\eqref{eq:qkdkey} first reaches zero when $p_{\rm click}(\eta)=p_{\rm m}$. At this point, Alice sends enough multiphoton pulses to account for all of Bob's detections. Attenuating the light before it leaves Alice's transmitter would change both probabilities and could allow the bound to remain positive at higher channel losses.

We next ask how the optimal excitation pulse width depends on the optical loss $L$ between Alice and Bob. For each value of $L$, we use Eq.~\eqref{eq:qkdkey} to calculate $S_0$, the lower bound on the average number of secret bits per excitation pulse in the absence of bit and phase errors. The subscript $0$ denotes this zero-error limit. We repeat the calculation for each combination of pulse shape $s$, area $\Theta$ and intensity FWHM $\tau_{\rm FWHM}$ considered, using the corresponding photon-number distribution $\{P_n\}$. The operation $\arg\max$ identifies the combination that gives the largest value of $S_0$. We denote the width of the selected pulse by $\tau_{\rm FWHM}^{\star}(L)$, where the star indicates the optimal width among those tested at that loss. We then write this choice as
\begin{equation}
 \tau_{\rm FWHM}^{\star}(L)=
 \underset{s,\Theta,\tau_{\rm FWHM}}{\arg\max}\;
 S_0\!\left(L;\{P_n\}\right).
 \label{eq:qkdopt}
\end{equation}
Here we focus on how single-photon purity affects the number of secret bits per excitation pulse in BB84.

\subsection{Passive four-detector BB84 receiver}

We next calculate how the photon-number distribution of Alice's pulses affects the pattern of clicks across Bob's four detectors. Bob uses a balanced non-polarizing beamsplitter for passive basis selection. One output is measured directly by a polarizing beamsplitter in the $Z=\{H,V\}$ basis; a half-wave plate at $22.5^{\circ}$ precedes the second polarizing beamsplitter and measures the $X=\{D,A\}$ basis. The four threshold detectors are labelled $\mathcal D=\{Z_{0},Z_{1},X_{0},X_{1}\}$. We record click events from all four detectors during each excitation cycle, but collecting four channels does not remove BB84 sifting: after Alice discloses her basis, an event is retained only when exactly one analyzer arm clicked and that arm matches Alice. If both detectors in that arm click, the measurement basis is known but the bit value is ambiguous. To avoid favouring either outcome, Bob privately assigns a bit value of $0$ or $1$ with equal probability. A cross-arm coincidence occurs when both arms register clicks in the same detection window, for example when the beamsplitter directs two photons from the same pulse into different arms. Since the clicks then identify no unique basis, we exclude the event from the sifted key and record it for diagnostic purposes. This is the standard rule used for the main benchmark; a strict all-multiple-click discard is evaluated only as a receiver-policy sensitivity test \cite{Beaudry2008,Tsurumaru2008,Kawakami2025}.

Consider a single photon leaving Alice's transmitter. It reaches Bob's receiver with probability $\eta=10^{-L/10}$. Each of Bob's four detectors has the same efficiency $\eta_{\rm det}$, so the probability that Bob detects the photon is $\xi=\eta\,\eta_{\rm det}$. We denote by $\kappa_j$ the probability that this photon causes detector $j$ to click, where $j$ labels one of the four detectors in $\mathcal D$.

To calculate these four probabilities, let $s=(A,a)$ specify the basis $A\in\{Z,X\}$ and the bit $a\in\{0,1\}$ chosen by Alice. We write $\bar A$ for the other basis and $1-a$ for the opposite bit. The balanced beamsplitter directs the photon into either arm with equal probability. In the arm corresponding to Alice's basis, the photon gives the correct bit $a$ with probability $1-e_{\rm pol}$ and the opposite bit $1-a$ with probability $e_{\rm pol}$, conditional on detection. We assume the same polarization error probability $e_{\rm pol}$ for both bits in either basis. In the other arm, each polarization prepared by Alice has equal overlap with the two measurement states, so the two bit values are equally likely. The probabilities that the photon produces a click at each of the four detectors are therefore
\begin{equation}
 \kappa_{A,a}=\frac{\xi}{2}(1-e_{\rm pol}),\quad
 \kappa_{A,1-a}=\frac{\xi}{2}e_{\rm pol},\quad
 \kappa_{\bar A,0}=\kappa_{\bar A,1}=\frac{\xi}{4}.
 \label{eq:kappa}
\end{equation}
For example, if Alice encodes bit $0$ in the $Z$ basis, $\kappa_{Z,0}$ and $\kappa_{Z,1}$ are the probabilities of a correct and an incorrect detection at $Z_0$ and $Z_1$, respectively. Each of the detectors $X_0$ and $X_1$ registers the photon with probability $\xi/4$. Since a single photon can trigger at most one detector, the four probabilities in Eq.~\eqref{eq:kappa} add up to the total detection probability, $\sum_{j\in\mathcal D}\kappa_j=\xi$. The remaining probability $1-\xi$ accounts for photons lost in the channel or missed by the detector. We treat dark counts separately. We assume independent photons in the encoded polarization mode, identical detector efficiencies, and an independent dark-click probability $d$ per detector and gate; afterpulsing, dead time, efficiency mismatch, and side channels are outside the calculation.

We first calculate the probability that a chosen group of detectors remains silent during one detection window. Let $\mathcal D=\{Z_0,Z_1,X_0,X_1\}$ be the set of all four detectors at Bob's receiver and let $S\subseteq\mathcal D$ be any subset, including the full set. For Alice's choice of basis and bit $s=(A,a)$, $N_S(s)$ denotes the probability that none of the detectors in $S$ clicks, irrespective of what happens at the other detectors.

For one photon, the probability of a detection anywhere in $S$ is the sum of the corresponding probabilities in Eq.~\eqref{eq:kappa}. We write $\kappa_j^{(s)}$ to make the dependence on Alice's choice $s$ explicit. The probability that the photon produces no click in $S$ is therefore $z=1-\sum_{j\in S}\kappa_j^{(s)}$. For a pulse containing $n$ photons, all $n$ must escape detection in $S$ in this case. We assume that each photon has the same probability $z$ of escaping detection in $S$, regardless of what happens to the other photons in the pulse. The probability that all $n$ photons escape detection in $S$ is therefore $z^n$. We weight each value of $z^n$ by the probability $P_n$ that the pulse contains $n$ photons. The resulting sum depends on the full photon-number distribution and cannot in general be inferred from $g_{\rm p}^{(2)}(0)$ alone. We write this sum as the probability-generating function $G(z)=\sum_{n=0}^{\infty}P_n z^n$~\cite{Zambra2005,Bulmer2022}.

The detectors in $S$ must also register no dark counts. Each detector has probability $1-d$ of registering no dark count in one window. Since dark counts occur independently, we multiply this factor once for each detector in $S$. For example, if $S=\{X_0,X_1\}$, both detectors must remain free of dark counts, giving a factor of $(1-d)^2$~\cite{Brougham2012}. Writing $|S|$ for the number of detectors in $S$ and combining these two independent probabilities gives
\begin{equation}
 N_S(s)=(1-d)^{|S|}G\!\left(1-\sum_{j\in S}\kappa_j^{(s)}\right).
 \label{eq:noclick}
\end{equation}
We can now use Eq.~\eqref{eq:noclick} to find the probability of any particular pattern of clicks. Suppose, for example, that we want the probability that both $Z_0$ and $Z_1$ click and neither $X_0$ nor $X_1$ clicks. We start with all shots in which both $X$ detectors remain silent. From these shots we subtract those in which $Z_0$ is also silent and those in which $Z_1$ is also silent. A shot in which all four detectors remain silent belongs to both groups. We have therefore subtracted it twice and must add it back once. This counting procedure is known as the principle of inclusion--exclusion~\cite{Bulmer2022}.

In general, let $C$ be the set of detectors that we require to click. The detectors in $\mathcal D\setminus C$ (i.e., all detectors except those in $C$) must remain silent. For each subset $T\subseteq C$, the term $N_{(\mathcal D\setminus C)\cup T}(s)$ gives the probability that all detectors outside $C$ and all those in $T$ remain silent. The term with $T=\varnothing$ gives the starting probability. Here, $|T|$ denotes the number of detectors in the subset $T$. The factor $(-1)^{|T|}$ subtracts the terms with one additional silent detector, adds back those with two, and continues with alternating signs. The probability $p(C|s)$ that precisely the detectors in $C$ click when Alice sends $s$ is therefore~\cite{Bulmer2022}
\begin{equation}
 p(C|s)=\sum_{T\subseteq C}(-1)^{|T|}
 N_{(\mathcal D\setminus C)\cup T}(s).
 \label{eq:clickmask}
\end{equation}
Each of Bob's four detectors can either click or remain silent. For each of the four BB84 states, the calculation therefore covers all $2^4=16$ possible patterns, including the case in which no detector clicks. We thus calculate the probability $Q$ of obtaining a sifted bit per excitation pulse and the probability $T$ that an excitation pulse produces an erroneous sifted bit. The quantum bit error rate (QBER) is then given by $E=T/Q$. We also calculate the probability that both arms register a click in the same detection window and the probability that both detectors in the arm matching Alice's basis click while the other arm remains silent. We use the photon-number probabilities calculated for the light leaving Alice's analyzer. Assuming a Poisson distribution for this light would determine all the $P_n$ from the mean photon number alone. Approximating the multiphoton probability $p_{\rm m}$ by $P_2$ would neglect pulses containing three or more photons. The monitored $n\geq6$ tail is conservatively placed at $n=6$ for click generation and is fully tagged.

The integrated pulsed autocorrelation and the multiphoton probability remain related by
\begin{equation}
 p_{\rm m}=\sum_{n\geq2}P_n
 \leq \frac{\mu^2g_{\rm p}^{(2)}(0)}{2},
 \qquad \mu=\sum_n nP_n,
 \label{eq:g2bound}
\end{equation}
with equality only when no states above $n=2$ are occupied \cite{Waks2002Security,Kupko2020}. Thus a measured $g_{\rm p}^{(2)}(0)$ must be understood as the integrated zero-delay HBT peak normalized by side-peak areas; a single histogram bin is not the quantity in Eq.~\eqref{eq:g2bound}. Because the number-resolved calculation supplies $P_n$, we use the exact $p_{\rm m}$ and retain the right-hand side only as an independently reported upper bound.

For BB84 without decoy states, we treat every multiphoton pulse as potentially insecure~\cite{Gottesman2004,Morrison2023}. Let $\bar Y_n$ denote the probability that Bob retains a bit after sifting given that Alice sends $n$ photons, averaged over the four BB84 states. With probability $P_0$, no photon leaves Alice's transmitter. In this case, only dark counts can produce a sifted bit, so these pulses contribute $Q_0=P_0\bar Y_0$ to $Q$. Since each multiphoton pulse can yield at most one sifted bit, subtracting $p_{\rm m}$ and $Q_0$ from $Q$ gives a lower bound $Q_1^{\rm L}$ on the probability per pulse of obtaining a sifted bit from a single-photon emission. Assigning all observed errors to these bits gives the conservative error estimate $e_1^{\rm U}$. We thus obtain
\begin{equation}
 Q_1^{\rm L}=\left[Q-p_{\rm m}-Q_0\right]_+,
 \qquad
 e_1^{\rm U}=\min\!\left(\frac{T}{Q_1^{\rm L}},\frac12\right),
 \label{eq:receiverbounds}
\end{equation}
where we evaluate $e_1^{\rm U}$ only for $Q_1^{\rm L}>0$. If $Q_1^{\rm L}=0$, dark counts and multiphoton pulses could account for all the sifted bits, so we set the secret key rate to zero. For our symmetric receiver, we estimate the asymptotic secret key rate, in bits per excitation pulse, using the BB84 tagging argument~\cite{Gottesman2004,Morrison2023},
\begin{equation}
 R_{\rm tag}=\left[
 Q_1^{\rm L}\{1-h_2(e_1^{\rm U})\}
 -f_{\rm EC}Qh_2(E)
 \right]_+,
 \label{eq:receiverkey}
\end{equation}
where $h_2$ is the binary entropy and $Q$ already includes basis sifting. The first term accounts for privacy amplification and the second for the information disclosed during error correction, with $f_{\rm EC}$ the error correction inefficiency. For comparison, we repeat the calculation using the receiver model's predictions for the single-photon contribution $P_1\bar Y_1$ and its error rate in place of $Q_1^{\rm L}$ and $e_1^{\rm U}$, respectively. Equation~\eqref{eq:receiverkey} allows us to compare the sources using the same receiver. For a finite set of experimental data, a composable security analysis would also account for the uncertainty in the estimated parameters, Bob's passive basis choice and the measured imperfections of the devices~\cite{Morrison2023,Kawakami2025}.

\subsection{Radiative enhancement and reduced phonon model}

We write the radiative enhancement as
\begin{equation}
 M=\frac{\Gamma}{\Gamma_0}=1+F_P,
\end{equation}
where $\Gamma_0^{-1}=\SI{0.8}{ns}$ and $F_P$ is the usual rate-based Purcell factor. We do not include coherent cavity dynamics; $M$ therefore isolates the competition between faster emission and fine-structure rotation.

To test the sensitivity of the excitation step to longitudinal-acoustic phonons, we use the super-Ohmic spectral density
\begin{equation}
 J(\omega)=\alpha\omega^3e^{-(\omega/\omega_c)^2},
 \label{eq:spectraldensity}
\end{equation}
with $\alpha=\SI{0.030}{ps^2}$ and $\omega_c=\SI{2.2}{ps^{-1}}$, representative of self-assembled InGaAs dots \cite{Koong2019}. The drive-dependent weak-coupling dephasing rate is
\begin{equation}
 \gamma_{\rm ph}(t)=\frac{\pi}{2}J(|\Omega_{\rm eff}(t)|)
 \coth\!\left(\frac{\hbar|\Omega_{\rm eff}(t)|}{2k_BT}\right).
 \label{eq:eid}
\end{equation}
To assess how phonons modify the radiative dynamics, we use Eqs.~\eqref{eq:spectraldensity} and \eqref{eq:eid} to describe excitation-induced dephasing in the Markovian approximation~\cite{Gustin2018}. We keep this distinction explicit because the central operating window follows from the radiative V-system dynamics and does not depend on the reduced phonon treatment.

\section{Bandwidth--splitting--lifetime window}

For the Gaussian pulse of Eq.~\eqref{eq:pulse}, we compare the fine-structure splitting with the excitation bandwidth and the rate of radiative decay. The two bright excitons $\ket{H}$ and $\ket{V}$ differ in energy by $\fss$, so their relative phase evolves at the angular frequency $\delta=\fss/\hbar$. We define the dimensionless parameters
\begin{equation}
 \begin{aligned}
  x&=\frac{\fss\sigma}{\hbar}=\delta\sigma,
  &y&=\frac{\fss T_1}{\hbar}=\delta T_1,\\
  x_{\rm I}&=\frac{\fss\tau_{\rm FWHM}}{\hbar}
  =2\sqrt{\ln2}\,x.
 \end{aligned}
 \label{eq:xy}
\end{equation}
Here $\sigma$ is the rms width of the Gaussian field envelope and $1/\sigma$ is the corresponding width of the field spectrum in angular frequency. Thus $x$ is the ratio of the separation of the two transitions to the spectral width of the pulse. The parameter $x_{\rm I}$ expresses the same comparison using the intensity full width at half maximum $\tau_{\rm FWHM}$. The pulse coherently addresses both fine-structure branches when $x\ll1$, equivalently $x_{\rm I}\ll2\sqrt{\ln2}$. The parameter $y$ is the relative phase, in radians, accumulated by the two exciton amplitudes over one radiative lifetime $T_1$. It tells us whether the exciton polarization has time to evolve appreciably before emission. After an instantaneous preparation of $\ket{B}$, free evolution at arbitrary pump angle $\theta$ gives a crossed population $e^{-\Gamma t}\sin^2(2\theta)\sin^2(\delta t/2)$. Its integrated radiative fraction is the established free-space result \cite{Vannucci2026}
\begin{align}
 \eta_\perp(\theta)&=\int_0^\infty dt\,\Gamma e^{-\Gamma t}
 \sin^2(2\theta)\sin^2\left(\frac{\delta t}{2}\right)\\
 &=\frac12\sin^2(2\theta)\frac{\delta^2}{\Gamma^2+\delta^2}
 =\frac12\sin^2(2\theta)\frac{y^2}{1+y^2}.
 \label{eq:crossanalytic}
\end{align}
We set the excitation polarization at $\theta=45^\circ$ to maximize conversion into the crossed polarization. Efficient conversion then requires $y\gtrsim1$. The two conditions combine into
\begin{equation}
 \boxed{\sigma\ll\frac{\hbar}{\fss}\lesssim T_1.}
 \label{eq:window}
\end{equation}
This shows that the middle timescale, $\hbar/\fss$, is not merely a quantity to be minimized. It must be much longer than the pulse width $\sigma$ yet short enough for the exciton polarization to evolve appreciably before radiative decay.

\section{Results}

\subsection{Influence of pulse bandwidth and fine-structure splitting on single-photon brightness and purity}

\begin{figure*}[t]
 \centering
 \includegraphics[width=0.89\textwidth]{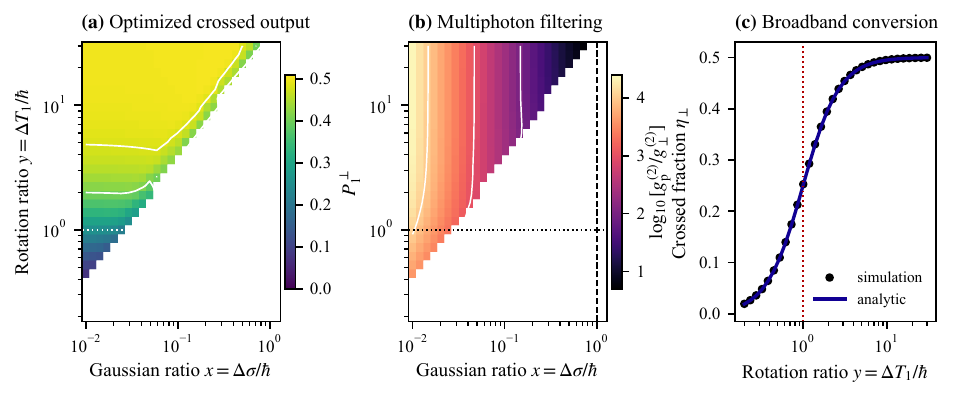}
 \caption{Dimensionless ideal-radiative bandwidth--splitting--lifetime map for Gaussian excitation at $\theta=45^\circ$, equal radiative rates, and an ideal broadband analyzer. (a) Crossed exactly-one probability after optimizing the incident area under the intrinsic constraint $g_{\rm p}^{(2)}(0)\leq0.01$. White regions have no feasible area in the scanned interval. White contours mark $\pperp=0.40$ and $0.48$; dotted and dashed lines mark $y=1$ and $x=1$, respectively. The intensity-FWHM coordinate is $x_{\rm I}=2\sqrt{\ln2}\,x$. (b) Logarithmic suppression factor $\log_{10}[g_{\rm p}^{(2)}(0)/g_{\perp}^{(2)}(0)]$; white contours mark suppression factors $10^2$, $10^3$, and $10^4$. (c) Simulated mean crossed fraction and Eq.~\eqref{eq:crossanalytic} in the broadband limit.}
 \label{fig:window}
\end{figure*}

Figure~\ref{fig:window} shows the number-resolved calculation in the variables of Eq.~\eqref{eq:xy}. At every grid point, the incident area is optimized over $0.75\pi\leq\Theta\leq1.25\pi$ to maximize $\pperp$ subject to the intrinsic constraint $g_{\rm p}^{(2)}(0)\leq0.01$. We choose this range to encompass the first maximum of the Rabi oscillation while allowing for shifts in the optimal pulse area arising from finite pulse duration, radiative decay and fine-structure splitting. The base lifetime is \SI{0.8}{ns}; changing the absolute lifetime while holding $x$ and $y$ fixed leaves the ideal radiative result invariant. White regions contain no feasible point within the scanned area interval.

The high-output region occupies $x\lesssim0.3$ and $y\gtrsim5$, where coherent preparation is retained and almost half of the emission is rotated into the crossed analyzer [Fig.~\ref{fig:window}(a)]. Panel (b) maps the multiphoton-filtering factor $g_{\rm p}^{(2)}(0)/g_{\perp}^{(2)}(0)$ from the same number-resolved calculation. The suppression exceeds $10^4$ in part of the feasible map; contours identify the subregions reaching factors $10^2$, $10^3$, and $10^4$ without implying that every bright point achieves them. In the broadband limit, the simulated mean crossed fraction follows Eq.~\eqref{eq:crossanalytic} with a maximum absolute difference of $2.3\times10^{-5}$ [Fig.~\ref{fig:window}(c)]. The small excess above one half at finite $x$ arises from emission during the driven evolution and vanishes in the impulsive limit, that is, when the pulse duration is so short compared with both the fine-structure timescale $\hbar/\fss$ and the radiative lifetime $T_1$ that negligible polarization rotation or radiative decay occurs during excitation.

In the ideal radiative model, quantum dots with different fine-structure splittings and radiative lifetimes exhibit the same calculated brightness and purity provided that $x$ and $y$ are unchanged and the pulse area is held fixed. The model assumes $\theta=45^\circ$, equal branch rates, broadband polarization detection, Gaussian excitation, and no differential branch dephasing. Absolute device brightness and the neutral--charged ranking additionally depend on collection and resource conventions, which are treated separately below.

\subsection{Polarization filtering of re-excitation events}

\begin{figure*}[t]
 \centering
\includegraphics[width=0.8\textwidth]{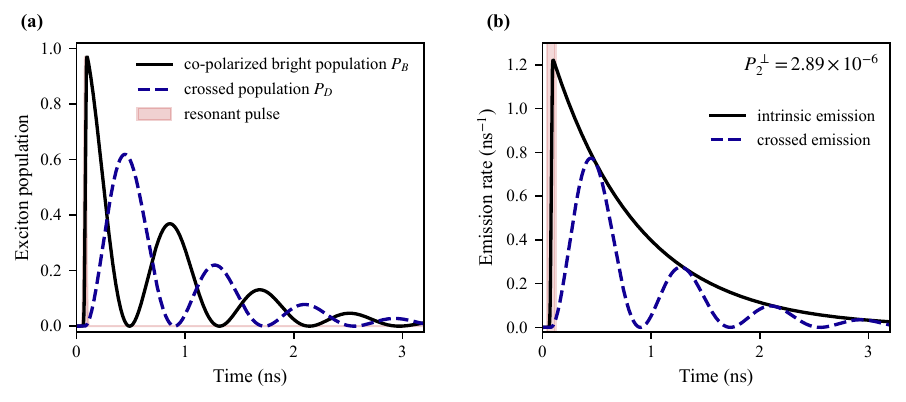}
 \caption{Time-domain mechanism at the representative $\pi$-pulse point. (a) Co-polarized bright and crossed exciton populations. The resonant pulse is shown on the same normalized scale. (b) Intrinsic and crossed emission rates. The crossed signal is delayed relative to the pulse-overlapping intrinsic emission, strongly suppressing the detected two-photon probability.}
 \label{fig:dynamics}
\end{figure*}

The crossed analyzer does more than impose a one-half collection loss. Figure~\ref{fig:dynamics} resolves the representative point $\Theta=\pi$, $\sigma=\SI{10}{ps}$, $\fss=\SI{5}{\micro\electronvolt}$, and $T_1=\SI{0.8}{ns}$. The total exciton population peaks at $0.978$; by the numerical Gaussian pulse boundary $t_0+8\sigma$ it has radiatively decayed to $0.909$. Subsequent fine-structure evolution transfers population periodically into $\ket{D}$ while radiative decay reduces the envelope. The crossed emission is therefore delayed relative to both the pump and the prompt intrinsic fluorescence.

This delay changes the number statistics. Intrinsically, the point gives $P_1=0.995446$ and $g_{\rm p}^{(2)}(0)=8.91\times10^{-3}$. After the crossed analyzer, $\pperp=0.491780$ while $g_{\perp}^{(2)}(0)=2.39\times10^{-5}$. The detected exactly-one-photon probability is retained at approximately one half of the intrinsic output, but the normalized multiphoton contribution is suppressed by a factor of $373$. The number-resolved propagation yields only $P_2^\perp=2.9\times10^{-6}$. A first photon emitted promptly during the pulse is predominantly co-polarized and rejected; producing two crossed photons additionally requires rotation, decay, and re-excitation before the short pulse has ended. Fine-structure precession and the analyzer thus form a passive polarization--time filter for the re-excitation pathway.

\begin{figure*}[t]
 \centering
 \includegraphics[width=0.89\textwidth]{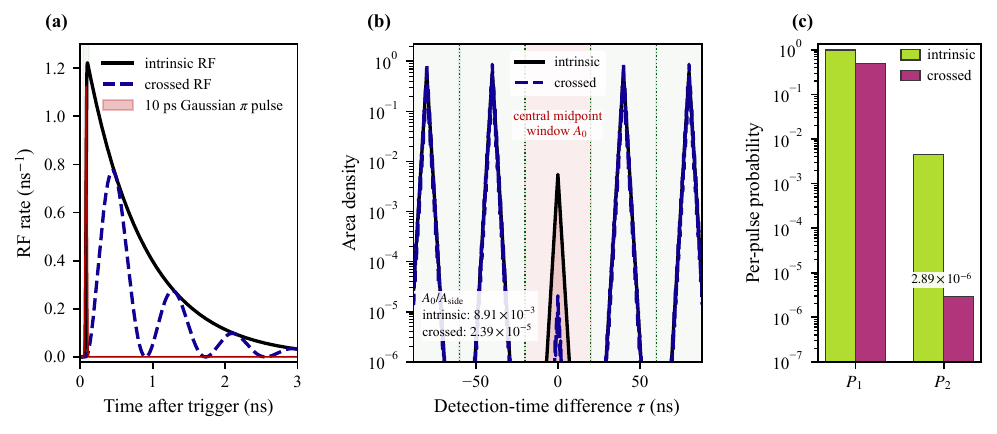}
 \caption{Connection between the number-resolved calculation and a pulsed resonance fluorescence (RF) measurement. (a) Intrinsic and crossed RF rates, with the Gaussian resonant $\pi$ pulse of amplitude width $\sigma=\SI{10}{ps}$ in red. (b) Simulated Hanbury Brown--Twiss (HBT) histogram for an illustrative pulse repetition period of \SI{40}{ns}. Olive dotted lines mark the midpoints between adjacent peaks and the red band marks the central integration window. (c) Exact one- and two-photon probabilities from the same simulation.}
 \label{fig:familiartrace}
\end{figure*}

Figure~\ref{fig:familiartrace} places the same result in the pulsed-correlation representation used in a laboratory HBT measurement. Figure~\ref{fig:familiartrace}(a) shows the direct master-equation fluorescence rates together with the narrow pump pulse, making the rejected prompt component explicit. In Fig.~\ref{fig:familiartrace}(b), every peak is integrated between the midpoints to its neighbours. For a pulse repetition period of \SI{40}{ns}, each window contains the full peak. We obtain the peak shapes from the autocorrelation of the simulated RF rate, including the full $20T_1$ decay interval. The second factorial moment of the photon-number distribution determines the integrated area $A_0$ of the central peak, shaded in red.

For the intrinsic channel the number-resolved result is $A_0/A_{\rm side}=8.914\times10^{-3}$; for the crossed channel it is $2.392\times10^{-5}$. The exact count blocks in Fig.~\ref{fig:familiartrace}(c) show where the reduction occurs: $P_1$ changes from $0.995446$ intrinsically to $0.491780$ after the analyzer, whereas $P_2$ falls from $4.487\times10^{-3}$ to $2.892\times10^{-6}$. The decrease is therefore a selective rejection of the two-photon pathway rather than a uniform one-half attenuation.

\subsection{Neutral--charged comparison at fixed resources}

\begin{figure*}[t]
 \centering
 \includegraphics[width=0.76\textwidth]{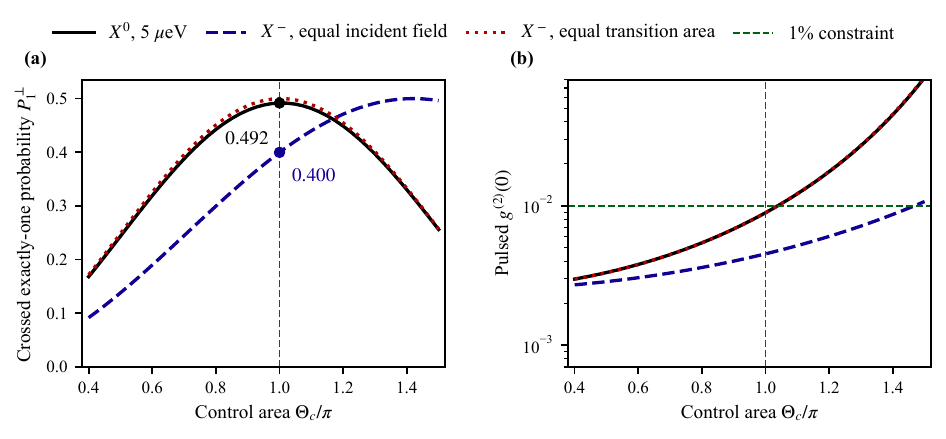}
 \caption{Resource-matched neutral--charged comparison for a Gaussian pulse with $\sigma=\SI{10}{ps}$ versus control area $\Theta_c$. (a) Crossed exactly-one probability. The neutral curve uses $\fss=\SI{5}{\micro\electronvolt}$. Equal-field $\xminus$ has $\Theta_{\rm inc}=\Theta_c$ and $\Theta_{\rm eff}=\Theta_c/\sqrt{2}$; equal-transition $\xminus$ has $\Theta_{\rm inc}=\sqrt{2}\Theta_c$ and $\Theta_{\rm eff}=\Theta_c$. (b) Intrinsic $\xzero$ and crossed $\xminus$ pulsed $g^{(2)}(0)$ with the $1\%$ constraint. Analyzer thinning leaves the trion's normalized $g^{(2)}$ unchanged.}
 \label{fig:resource}
\end{figure*}

Figure~\ref{fig:resource} separates the two resource conventions over the control-area scan. At $\Theta_c=\pi$, Table~\ref{tab:central} gives $\pperp=0.491780$ for $\xzero$ and $0.399741$ for $\xminus$ when both receive the same incident $\pi$ pulse. The neutral source therefore provides a $23\%$ relative increase in crossed exactly-one probability at fixed incident field. If the selected trion transition is instead assigned the same effective area, the required incident area is $\sqrt{2}\pi$ and its crossed result is $0.499978$; this transition-calibrated case is slightly brighter because the circular photon has an immediate one-half analyzer projection and does not require precession.

The distinction also appears in the purity. The linear polarizer acts on the circularly polarized trion emission through independent thinning, that is, each photon has a probability of $1/2$ of passing through the polarizer, regardless of whether any other photon passes through. This leaves the normalized $g^{(2)}$ unchanged. In contrast, the neutral analyzer is dynamically correlated with emission time and removes most prompt re-excitation events. The comparison is consequently not a universal statement that one charge state is better. It states the conditions under which a neutral dot uses a fixed linearly polarized pulse more efficiently. If the incident area available to the trion is increased to approximately $\sqrt{2}\pi$, the trion transition reaches its own $\pi$ pulse and its crossed probability approaches one half.

At zero FSS, the transition-matched intrinsic $\xzero$ and $\xminus$ distributions agree to numerical precision at the standard pulse: both give $P_1=0.9954635$ and $g_{\rm p}^{(2)}(0)=8.9208\times10^{-3}$. Differences at equal incident field arise from the trion's $1/\sqrt{2}$ drive projection, whereas differences after crossed analysis arise from polarization dynamics. At zero FSS, the neutral exciton retains the polarization of the excitation pulse, so no fluorescence passes through the ideal crossed analyzer and $g_{\perp}^{(2)}(0)$ is undefined for $\xzero$. At $\fss=\SI{5}{\micro\electronvolt}$ and equal effective transition pulse areas, the two sources have comparable single-photon brightness after the crossed analyzer ($\pperp=0.492$ for $\xzero$ and $0.500$ for $\xminus$), yet $g_{\perp}^{(2)}(0)$ is $373$ times lower for $\xzero$ than for $\xminus$ (Table~\ref{tab:central}).

\begin{table}[t]
 \caption{Central operating point: Gaussian pulse with control area $\Theta_c=\pi$, $\sigma=\SI{10}{ps}$ (intensity FWHM \SI{16.651}{ps}), $T_1=\SI{0.8}{ns}$, ideal analyzer, and $\fss=\SI{5}{\micro\electronvolt}$ for $\xzero$. The incident area is $\pi$ for $\xzero$ and the equal-field $\xminus$ case, but $\sqrt{2}\pi$ for the equal-transition-area $\xminus$ case.}
 \label{tab:central}
 \begin{ruledtabular}
 \begin{tabular}{lcc}
 Observable & $P_1$ & $g_{\rm p}^{(2)}(0)$\\
 \hline
 $\xzero$, intrinsic & 0.995446 & $8.91\times10^{-3}$\\
 $\xzero$, crossed & 0.491780 & $2.39\times10^{-5}$\\
 $\xminus$, crossed, equal incident field & 0.399741 & $4.52\times10^{-3}$\\
 $\xminus$, crossed, equal transition area & 0.499978 & $8.92\times10^{-3}$\\
 \end{tabular}
 \end{ruledtabular}
\end{table}

\subsection{Radiative enhancement trade-off}

\begin{figure*}[t]
 \centering
 \includegraphics[width=0.76\textwidth]{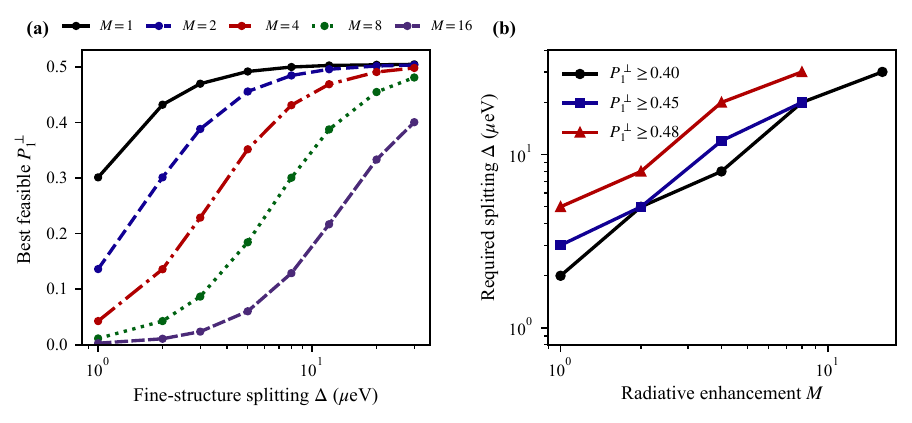}
 \caption{Radiative-enhancement trade-off. (a) Best crossed $P_1$ satisfying the $1\%$ intrinsic $g^{(2)}$ constraint after optimizing pulse width and area at each FSS. (b) Minimum sampled FSS required to exceed three crossed-probability thresholds as the radiative rate is enhanced by $M=\Gamma/\Gamma_0$. Missing points indicate that the threshold was not reached up to \SI{30}{\micro\electronvolt}.}
 \label{fig:purcell}
\end{figure*}

Radiative enhancement shortens the time available for polarization rotation. Replacing $T_1$ by $T_1/M$ changes the second design coordinate to
\begin{equation}
 y_M=\frac{\fss T_1}{\hbar M}.
\end{equation}
Figure~\ref{fig:purcell}(a) maximizes $\pperp$ over the simulated pulse widths at each FSS. For $M=1$, $\pperp\geq0.48$ is reached by $\fss=\SI{5}{\micro\electronvolt}$. The required splitting rises to \SI{8}{\micro\electronvolt} for $M=2$, \SI{20}{\micro\electronvolt} for $M=4$, and \SI{30}{\micro\electronvolt} for $M=8$ [Fig.~\ref{fig:purcell}(b)]. At $M=16$, the maximum achievable $\pperp$ within the simulated range falls to $0.401$, even at a fine-structure splitting of \SI{30}{\micro\electronvolt}. A high Purcell factor is therefore not automatically beneficial to a source that relies on FSS conversion: the device must provide a proportionally larger splitting or a polarization-selective photonic channel that performs the conversion independently.

\subsection{Robustness and experimental limits}

\begin{figure*}[t]
 \centering
 \includegraphics[width=0.8\textwidth]{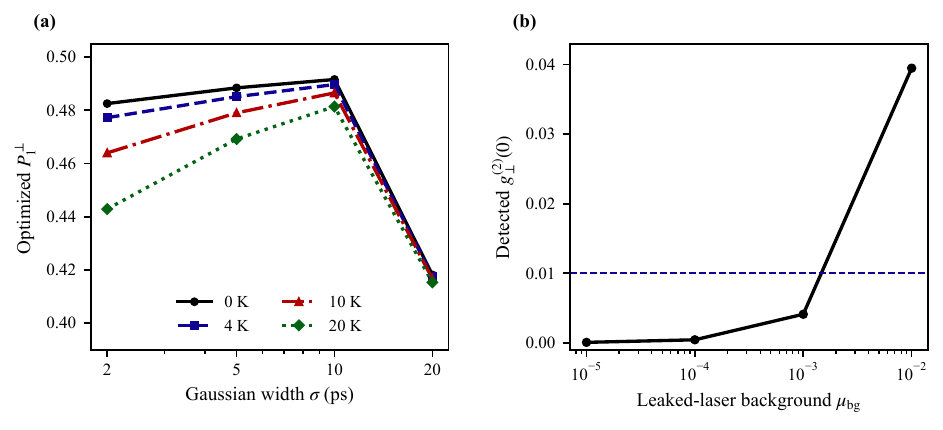}
 \caption{Sensitivity to realistic effects at $\fss=\SI{5}{\micro\electronvolt}$. (a) Optimized crossed $P_1$ with drive-induced phonon dephasing. (b) Detected $g^{(2)}(0)$ versus independent Poisson pump background. The dashed line marks $1\%$.}
 \label{fig:realistic}
\end{figure*}

Figure~\ref{fig:realistic}(a) applies the reduced phonon model of Eq.~\eqref{eq:eid}. At \SI{4}{K} and $\sigma=\SI{10}{ps}$, the optimized crossed probability decreases only from $0.4918$ to $0.4897$. Shorter, more intense pulses are more sensitive: at $\sigma=\SI{2}{ps}$, raising the temperature from $0$ to \SI{20}{K} reduces $\pperp$ from $0.4825$ to $0.4429$. This produces a practical lower bound on pulse duration that is absent from the purely radiative inequality in Eq.~\eqref{eq:window}. The optimum is therefore a window rather than the limit $\sigma\rightarrow0$.

Finite analyzer extinction admixes co-polarized source photons but is not the dominant limitation in this model. An extinction of $10^{-3}$ changes the central crossed $g^{(2)}$ only to $4.2\times10^{-5}$. In contrast, independent leaked-laser background directly populates higher detected number states [Fig.~\ref{fig:realistic}(b)]. For the total signal, including both polarizations and the laser background, we require $g_{\rm p}^{(2)}(0)\leq0.01$. This means that the area of the zero-delay coincidence peak must be at most $1\%$ of the mean area of the side peaks. For a mean background photon number per pulse of $\mu_{\rm bg}=10^{-3}$, the optimal pulse area satisfies this condition and gives $\pperp=0.4880$ and $g_{\perp}^{(2)}(0)=4.11\times10^{-3}$ after the crossed analyzer. At $\mu_{\rm bg}=10^{-2}$, every pulse area tested gives $g_{\rm p}^{(2)}(0)>0.01$. This Poisson convolution models independent background photons; coherent pump leakage that can interfere with resonance fluorescence is outside the model.

The four-level trion brightness is insensitive to quasi-static ground-spin fields during a \SI{10}{ps} Gaussian pulse: averaging 48 realizations changes its crossed $P_1$ from $0.399741$ to $0.399612$ even when the three Overhauser components are independent zero-mean Gaussian variables with standard deviation \SI{2}{ns^{-1}}. However, this does not imply immunity of the trion optical coherence. Spin-dependent Raman frequencies and nuclear fluctuations act on longer timescales \cite{Malein2016}; a complete treatment of those effects requires a frequency-resolved spin--photon model and is not part of the photon-number calculation reported here.

\subsection{Pulse-only brightness--purity design rule}

\begin{figure*}[t]
 \centering
 \includegraphics[width=0.8\textwidth]{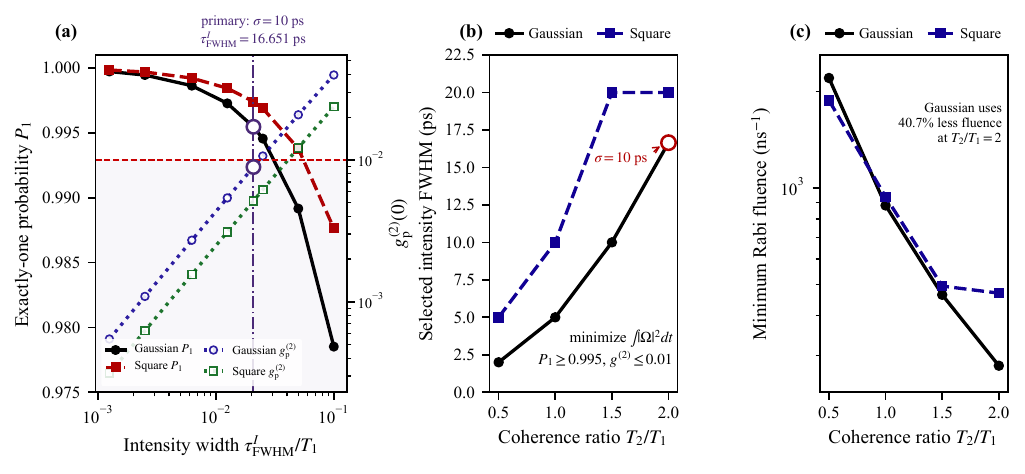}
 \caption{Pulse-only optimization at $\fss=0$. (a) Exactly-one probability and pulse-integrated $g_{\rm p}^{(2)}(0)$ for Gaussian and square $\pi$ pulses at $T_1=\SI{0.8}{ns}$ and $T_2=2T_1$, plotted against the common intensity-FWHM coordinate. Filled-marker traces show $P_1$; open-marker dotted traces show $g_{\rm p}^{(2)}(0)$. The horizontal line marks $g_{\rm p}^{(2)}(0)=0.01$, and the vertical marker identifies the standard Gaussian width $\sigma=\SI{10}{ps}$ (intensity FWHM \SI{16.651}{ps}). (b) Minimum-fluence sampled intensity FWHM satisfying $P_1\geq0.995$ and $g_{\rm p}^{(2)}(0)\leq0.01$ as a function of $T_2/T_1$; the central Gaussian point is additionally labelled by $\sigma$. (c) Rabi fluence of the same constrained optima. At $T_2=2T_1$, the standard Gaussian uses $40.65\%$ less fluence than the optimized square pulse.}
 \label{fig:pulseopt}
\end{figure*}

We now remove fine-structure conversion and ask what can be learned from the pulse alone. At $\fss=0$, the selected neutral bright state is an exact two-level system, so the result applies to any isolated two-level optical transition compared at fixed effective transition area; trion incident-field projection and analyzer conventions remain separate. Figure~\ref{fig:pulseopt}(a) shows the transform-limited case $T_1=\SI{0.8}{ns}$ and $T_2=2T_1$. For Gaussian $\pi$ pulses, increasing the intensity FWHM from \SI{1}{ps} to \SI{80}{ps} reduces the Rabi fluence but increases the time available for decay and re-excitation. Correspondingly, $P_1$ decreases from $0.999727$ to $0.978519$, while $g_{\rm p}^{(2)}(0)$ increases from $5.46\times10^{-4}$ to $3.98\times10^{-2}$. The brightness-only optimization in Eq.~\eqref{eq:pulseopt} therefore selects the shortest sampled width. This grid-boundary result is not, by itself, a finite physical optimum.

The resource-aware constraint in Eq.~\eqref{eq:resourceopt} gives a directly usable recommendation. The established \SI{10}{ps} Gaussian pulse---meaning $\sigma=\SI{10}{ps}$ and hence intensity FWHM \SI{16.651}{ps}---has $P_1=0.995464$, $g_{\rm p}^{(2)}(0)=8.921\times10^{-3}$, peak Rabi frequency $125.331\,\mathrm{ns}^{-1}$, and $\Phi_\Omega=278.416\,\mathrm{ns}^{-1}$. It is the minimum-fluence sampled Gaussian satisfying $P_1\geq0.995$ and $g_{\rm p}^{(2)}(0)\leq0.01$ at $T_2=2T_1$. The next wider sampled Gaussian, with intensity FWHM \SI{20}{ps}, has $g_{\rm p}^{(2)}(0)=1.067\times10^{-2}$ and fails the purity constraint.

The comparison across coherence times is most naturally expressed through $T_2/T_1$ and $\tau_{\rm FWHM}/T_1$. At $T_1=\SI{0.8}{ns}$, the minimum-fluence Gaussian FWHM increases through $2$, $5$, $10$, and \SI{16.651}{ps} as $T_2/T_1$ increases through $0.5$, $1$, $1.5$, and $2$ [Fig.~\ref{fig:pulseopt}(b)]. The corresponding Gaussian amplitude widths are $1.201$, $3.003$, $6.006$, and \SI{10}{ps}. Shorter coherence therefore requires a shorter drive to preserve the target population. Scaling $T_1$, $T_2$, and the pulse width together leaves the ideal result unchanged.

At the lifetime-limited ratio $T_2/T_1=2$, and for the sampled ratios $T_2/T_1\geq1$, Gaussian excitation reaches the stated targets at lower drive cost than the square comparator. At $T_2=2T_1$, the optimized square uses a \SI{20}{ps} duration, area $0.975\pi$, and Rabi fluence $\Phi_\Omega=469.115\,\mathrm{ns}^{-1}$ to give $P_1=0.995272$ and $g_{\rm p}^{(2)}(0)=5.737\times10^{-3}$. The \SI{10}{ps} Gaussian ($\tau_{\rm FWHM}=\SI{16.651}{ps}$) therefore requires $40.65\%$ less Rabi fluence, while satisfying the same brightness and purity constraints [Fig.~\ref{fig:pulseopt}(c)]. Gaussian excitation is therefore used as the standard for the central lifetime-limited case. At the shortest sampled coherence ratio, $T_2/T_1=0.5$, the square comparator instead has the lower fluence.

\subsection{How source brightness and purity affect the secret key rate in BB84}

\begin{figure*}[t]
 \centering
 \includegraphics[width=0.89\textwidth]{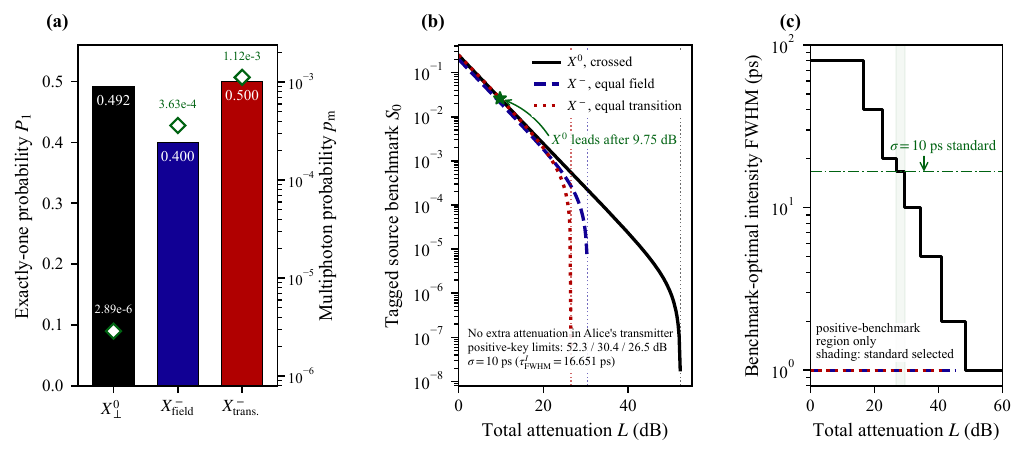}
 \caption{Ideal source-isolated tagged-pulse BB84 benchmark from the exact post-analyzer $P_0$--$P_5$ distributions and conservatively tagged omitted tail. (a) Central-point exactly-one and multiphoton probabilities for $\xzero$ and the two $\xminus$ resource conventions. (b) Source benchmark $S_0$ versus post-Alice attenuation for the same Gaussian pulse with $\sigma=\SI{10}{ps}$ (intensity FWHM \SI{16.651}{ps}). Markers identify fixed-distribution positivity crossings, not maximum loss or distance limits. (c) Intensity FWHM selected by maximizing $S_0$ over the sampled Gaussian widths and areas at each attenuation, without trusted source pre-attenuation. The pale olive-green shading marks only the interval in which the $\xzero$ optimizer selects the standard $\sigma=\SI{10}{ps}$ pulse. No Hong--Ou--Mandel visibility or photon-indistinguishability model enters any panel.}
 \label{fig:qkd}
\end{figure*}

Figure~\ref{fig:qkd} applies Eqs.~\eqref{eq:qkdclick} and \eqref{eq:qkdkey} directly to the post-analyzer $P_0$--$P_5$ distributions plus the conservatively tagged monitored tail. At the common \SI{10}{ps} Gaussian operating point, the neutral source has $P_1=0.491780$ and $p_{\rm m}=2.892\times10^{-6}$. The charged source at equal incident field has $P_1=0.399741$ and $p_{\rm m}=3.626\times10^{-4}$, while the equal-transition-area charged source has $P_1=0.499978$ and $p_{\rm m}=1.124\times10^{-3}$ [Fig.~\ref{fig:qkd}(a)]. Fine-structure-assisted filtering therefore lowers the multiphoton probability by factors of $125$ and $389$, respectively, relative to the two charged-source conventions.

In the absence of bit and phase errors, $S_0$ is a lower bound on the average number of secret bits per excitation pulse. At zero channel loss, Eq.~\eqref{eq:qkdkey} reduces to $S_0=P_1/2$ because Alice and Bob choose the same basis in half of the excitation cycles on average. For the same incident field, we obtain $0.245890$ secret bits per excitation pulse for the neutral exciton and $0.199871$ for the trion, giving the neutral exciton a $23.0\%$ advantage. Increasing the incident field amplitude for the trion by a factor of $\sqrt{2}$ gives both sources the same effective pulse area of $\pi$. At zero loss, the bound for the trion then rises to $0.249989$ secret bits per excitation pulse, $1.67\%$ above that for the neutral exciton. As the channel loss increases, the lower multiphoton probability of the neutral exciton outweighs this small advantage. The first loss value at which we find a higher $S_0$ for the neutral exciton is \SI{9.75}{dB} [Fig.~\ref{fig:qkd}(b)]. At \SI{30}{dB} of loss and for the same incident field, the lower bounds are $2.444\times10^{-4}$ secret bits per excitation pulse for the neutral exciton and $1.894\times10^{-5}$ for the trion. At the same loss, matching the effective pulse areas gives a zero lower bound for the trion because its multiphoton pulses alone could account for all of Bob's detections.

For the fixed post-analyzer distributions, the positivity crossing $p_{\rm click}=p_{\rm m}$ occurs at \SI{52.305}{dB} for the central neutral point, \SI{30.432}{dB} for the equal-incident trion, and \SI{26.500}{dB} for the equal-transition trion. These crossings are diagnostics of the unattenuated source distributions, not maximum tolerable losses: trusted source attenuation, which is not optimized here, would alter $P_n$ before the untrusted channel. They are also neither fibre-distance predictions nor complete secure-key-rate claims. Dark counts, encoding errors, error correction, finite-key statistics, detector dead time, and basis-dependent mode mismatch would all change a device key rate.

Optimizing the sampled Gaussian family for the fixed-distribution task illustrates why the preferred pulse depends on the application [Fig.~\ref{fig:qkd}(c)]. Near zero attenuation the neutral source selects an intensity FWHM of \SI{80}{ps} and area $1.05\pi$, maximizing $P_1$ and giving $S_0=0.255396$. As attenuation increases, the tagged multiphoton penalty becomes progressively more important. The established $\sigma=\SI{10}{ps}$ pulse (intensity FWHM \SI{16.651}{ps}, area $\pi$) is selected throughout the finite interval from \SI{26.75}{dB} to \SI{29.25}{dB} on the \SI{0.25}{dB} grid. The optimum then moves to an intensity FWHM of \SI{10}{ps} at \SI{30}{dB}, \SI{5}{ps} at \SI{40}{dB}, and \SI{1}{ps} at \SI{50}{dB}. This is a concrete task for which the retained \SI{10}{ps} Gaussian-amplitude width is optimal within the sampled ideal model, conditional on no trusted source pre-attenuation. The task optimization uses exact number statistics but no wave-packet-overlap parameter: photons from different excitation cycles never interfere in this source-isolated BB84 scenario.

\subsection{Passive four-detector receiver benchmark}

We finally compare the literal finite-FSS neutral source before and after crossed-polarization selection. At the standard operating point the unfiltered intrinsic distribution has $P_1=0.995446$, $p_{\rm m}=4.49003\times10^{-3}$, and $g_{\rm p}^{(2)}(0)=8.91418\times10^{-3}$. The FSS-crossed output has $P_1=0.491780$, $p_{\rm m}=2.89237\times10^{-6}$, and $g_{\rm p}^{(2)}(0)=2.39184\times10^{-5}$. It therefore retains $49.403\%$ of the intrinsic exactly-one probability while suppressing $p_{\rm m}$ by a factor of $1552$ and normalized $g^{(2)}$ by a factor of $372.7$.

An ordinary attenuator is the more incisive control because the crossed analyzer transmits approximately half of the desired photons. Independent retention with probability $t$ transforms the distribution as
\begin{equation}
 P_k^{(t)}=\sum_{n=k}^{6}\binom{n}{k}t^k(1-t)^{n-k}P_n.
 \label{eq:thinning}
\end{equation}
For $t=1/2$, the intrinsic source gives $P_1=0.499968$ and $p_{\rm m}=1.12334\times10^{-3}$, while its normalized $g^{(2)}$ is unchanged. The FSS-crossed source consequently retains $98.362\%$ of this control's $P_1$ but has a $388.4$-fold smaller multiphoton probability. This near-equal-throughput comparison shows that the purity gain is not a generic consequence of throwing away one half of the light: the time-dependent neutral-exciton polarization preferentially rejects the prompt re-excitation component.

\begin{figure*}[t]
\centering
\includegraphics[width=0.99\textwidth]{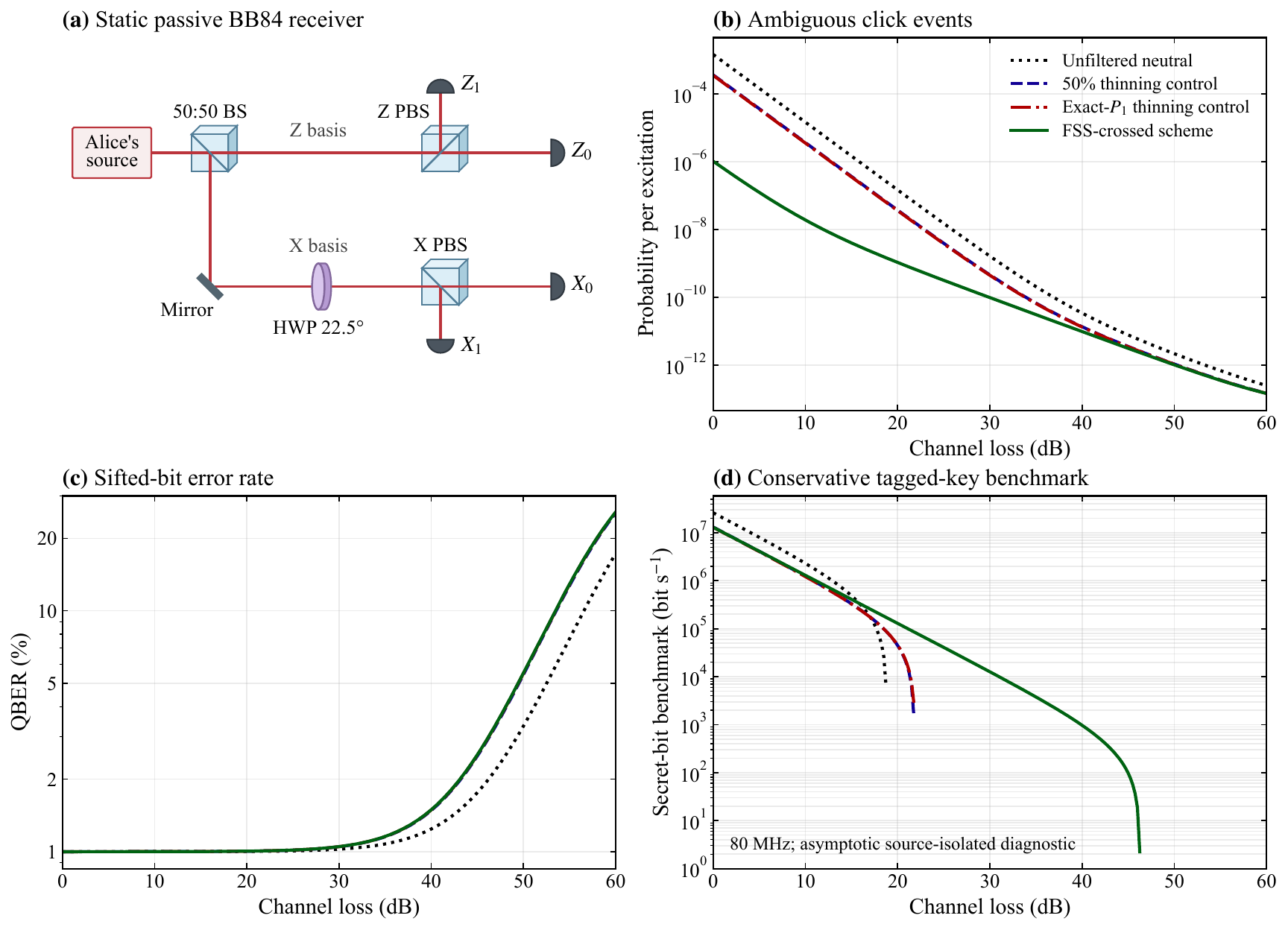}
 \caption{Passive four-detector BB84 calculation from exact source photon-number distributions. (a) A balanced non-polarizing beamsplitter feeds a direct $H/V$ polarizing beamsplitter and a fixed $22.5^{\circ}$ half-wave-plate plus $D/A$ polarizing-beamsplitter arm. In each detection gate, Bob records whether each of the four threshold detectors clicks. Cross-arm coincidences are discarded, and within-arm double clicks are assigned a random bit. (b) Ambiguous multiple-click probability and (c) sifted QBER for the FSS-crossed source, the same intrinsic source before filtering, ordinary one-half thinning, and exact-$P_1$-matched thinning. (d) Conservative tagged benchmark converted to bit\,s$^{-1}$ using the illustrative \SI{80}{MHz} excitation clock; division by that frequency gives bits per excitation. Receiver parameters are $\eta_{\rm det}=0.8$, $e_{\rm pol}=0.01$, $d=10^{-7}$ per detector and gate, and $f_{\rm EC}=1.16$. The exact $P_0$--$P_5$ values, not $g^{(2)}$ alone, drive the click calculation. Curves are asymptotic source-isolated diagnostics rather than finite-key or composable device rates.}
 \label{fig:receiver}
\end{figure*}

Figure~\ref{fig:receiver} applies Eqs.~\eqref{eq:clickmask}--\eqref{eq:receiverkey} with $\eta_{\rm det}=0.8$, $e_{\rm pol}=0.01$, $d=10^{-7}$ per detector and gate, and $f_{\rm EC}=1.16$. These are explicit illustrative receiver parameters, not measured specifications; the bit-rate ordinate in Fig.~\ref{fig:receiver}(d) additionally assumes an \SI{80}{MHz} excitation clock. At zero channel loss, the FSS-crossed and one-half-thinned sources give $R_{\rm tag}=0.162380$ and $0.164275$ bits per excitation, respectively; their QBERs are both $1.0000\%$. The crossed source nevertheless produces only $1.00\times10^{-6}$ cross-arm coincidences per excitation, compared with $3.60\times10^{-4}$ for ordinary one-half thinning. Its total multiple-click probability is likewise reduced from $4.53\times10^{-4}$ to $1.28\times10^{-6}$.

The tagged penalty becomes decisive after modest downstream loss. On the \SI{0.25}{dB} grid, the crossed source first overtakes the one-half-thinned control at \SI{4.75}{dB} and the brighter unfiltered distribution at \SI{16.0}{dB}. At \SI{20}{dB}, it gives $R_{\rm tag}=1.620\times10^{-3}$ bits per excitation, $2.90$ times the one-half-thinned value; the unfiltered benchmark is already zero. At \SI{30}{dB}, only the crossed distribution remains positive, with $R_{\rm tag}=1.582\times10^{-4}$. The last positive grid points are \SI{46.25}{dB}, \SI{21.75}{dB}, and \SI{18.75}{dB} for the crossed, one-half-thinned, and unfiltered distributions, respectively. They are sampled positivity points of this fixed-source, asymptotic model and not claims of secure distance.

With ideal alignment and no dark counts, the QBER is zero for all the photon-number distributions considered, despite differences in their multiphoton probabilities. Under the nominal model, the crossed source has a slightly \emph{higher} QBER at high loss because its lower brightness after the analyzer allows dark counts to dominate sooner. Although a lower $g^{(2)}(0)$ does not in itself prevent bit flips in BB84, suppressing multiphoton emission through FSS-assisted filtering has two advantages. It reduces the fraction of pulses that must be treated as potentially insecure and the probability that more than one detector clicks in the same detection window. Whether these multiple clicks lead to bit errors or discarded events depends on how Bob handles them.

\section{Discussion}

Polarization-dependent interference and FSS beats are established experimentally \cite{Chen2017,Dada2017}, and Ollivier \emph{et al.} directly connected delayed cross-polarized neutral-exciton emission with reduced collected re-excitation relative to a trion \cite{Ollivier2021HOM}. We have identified the regime in which nearly half of all excitation pulses yield exactly one photon at the output of the crossed polarizer while multiphoton events are strongly suppressed. We also show that, for a given pulse duration and radiative lifetime, the fine-structure splitting must be large enough for the exciton polarization to rotate appreciably before recombination, yet small enough for the pulse to excite both transitions coherently [Eq.~\eqref{eq:window}]. We calculate the full photon-number distribution $\{P_n\}$ for each source and compare neutral and charged excitons at equal incident field and at equal transition pulse area. We also optimize the incident pulse fluence and examine how radiative enhancement and experimental imperfections affect brightness and purity. Finally, we estimate the BB84 secret key rate as a function of channel loss, keeping the photon-number distribution of each source fixed.

The pulse-only scan separates this FSS mechanism from the more general brightness--purity compromise of resonant preparation. In an ideal radiative model, maximizing $P_1$ under a $g^{(2)}$ cap drives the solution to the shortest sampled pulse. At fixed pulse area and shape, however, halving the pulse width doubles the required incident energy. The choice of pulse width therefore also depends on the energy available per pulse. Minimizing Rabi fluence at fixed $P_1$ and $g^{(2)}$ produces a finite and experimentally interpretable choice. For a transform-limited \SI{0.8}{ns} emitter, it recovers the \SI{10}{ps} Gaussian-amplitude width used throughout this work. The pulse families are tabulated on common intensity-FWHM and incident-area coordinates, and the constrained optima show why Gaussian excitation is the standard here: it reaches the target region with substantially lower incident-drive fluence.

The map also clarifies what is and is not meant by a neutral-exciton advantage. At zero FSS, the laser-selected bright state is exactly a two-level system and has no intrinsic probability advantage over a transition-matched trion. At finite FSS, $\xzero$ can outperform $\xminus$ under the same incident linear field because the coherent neutral bright state uses the full field amplitude.

The one-half crossed-output scale has different physical origins for the neutral and charged excitons. For $\xzero$, dividing the incident intensity equally between the two eigenpolarizations does not necessarily halve the excitation probability. The two components of a diagonally polarized pulse coherently drive the transition from the common ground state to a single bright superposition of the FSS eigenstates. The full pulse area therefore contributes to this transition, and the intrinsic excitation probability can approach unity. When the exciton polarization precesses rapidly compared with radiative decay, the crossed analyzer transmits approximately half of the fluorescence integrated over the decay. For $\xminus$, the two circular transitions originate from orthogonal resident-spin states and do not form the same coherent bright superposition. A linearly polarized field supplies only $1/\sqrt{2}$ of its amplitude to either transition, while a crossed linear analyzer independently transmits one half of the circular fluorescence. A coherent bichromatic pulse with branch-matched polarizations could provide additional control over $\xzero$ preparation, but it would not by itself solve resonant-pump rejection because each pump component occupies the same frequency--polarization mode as the corresponding resonance fluorescence. Exceeding the static one-half collection scale would therefore require an additional pump-separation mechanism and lies outside the present comparison.

The BB84 calculation makes the consequence of the filtered photon-number distribution explicit. At equal transition pulse area and zero attenuation, the trion is slightly brighter and gives a larger value of $S_0$ (the lower bound on the average number of secret bits per excitation pulse in the absence of bit and phase errors). Here, the loss refers to attenuation in the optical channel between Alice and Bob, after the light has passed through Alice's crossed polarizer. As this loss increases, the lower multiphoton probability of the neutral exciton outweighs the trion's small brightness advantage. In our calculations, \SI{9.75}{dB} is the first loss value at which the neutral exciton gives a higher bound $S_0$ on the number of secret bits per excitation pulse. At \SI{30}{dB} of loss, the neutral exciton gives a value of $S_0$ that is $12.9$ times that of the trion for the same incident field. When we increase the incident field to give the trion the same effective pulse area as the neutral exciton, the trion's multiphoton pulses alone could account for all of Bob's detections. The lower bound $S_0$ for the trion is therefore zero.

The explicit receiver calculation sharpens that interpretation. Against ordinary one-half thinning, it holds the accepted single-photon probability nearly fixed while changing the temporal--polarization correlation of multiphoton events. The resulting $388$-fold reduction of $p_{\rm m}$ barely changes the low-loss QBER, yet it reduces ambiguous multiple clicks by more than two orders of magnitude and prevents the conservative tagged subtraction from overwhelming the detected gain at moderate loss. FSS-assisted selection therefore reduces the fraction of pulses that must be treated as potentially insecure while retaining nearly the same single-photon output.

The calculated multiphoton suppression is experimentally testable. For a quantum dot with tunable FSS, the crossed brightness can be measured as a function of the splitting at fixed pulse duration and radiative lifetime. As the FSS increases, the crossed brightness is expected to rise as the exciton polarization evolves more rapidly before radiative decay. At sufficiently large splittings, however, the excitation bandwidth becomes insufficient to address both transitions coherently, and the crossed brightness decreases [see Eq.~\eqref{eq:window}]. In a complementary measurement, one can vary the Gaussian pulse width $\sigma$ at fixed FSS and $T_1$ while measuring pulsed $g^{(2)}(0)$ simultaneously in the polarization-summed and crossed channels. Varying $\sigma$ changes $x$ while leaving $y$ unchanged. The crossed $g^{(2)}$ should remain below the intrinsic value most strongly for pulses short compared with $T_1$, because the rejected prompt component is then the one associated with re-excitation. A joint measurement of intrinsic and crossed number statistics would distinguish this mechanism from a simple 50\% polarization loss.

Several extensions are required for device-specific quantitative prediction. Equal oscillator strengths and equal radiative rates were assumed. The radiative-enhancement scan does not include coherent cavity coupling or polarization-dependent Purcell factors. The phonon calculation is a weak-coupling Markovian sensitivity test; short-pulse quantitative predictions should be repeated with a variational or polaron master equation \cite{Gustin2018}. Spectral diffusion and two-time wave-packet-overlap calculations are outside the present number-resolved model. The receiver assumes symmetric independent threshold detectors, basis-independent states, and independent dark clicks; detector mismatch, afterpulsing, dead time, finite-size statistics, decoy estimation, and side channels require a dedicated security analysis. The click probabilities are exact once a post-analyzer $P_n$ distribution and receiver model are specified, but Eqs.~\eqref{eq:qkdkey} and \eqref{eq:receiverkey} remain source-isolated asymptotic benchmarks rather than composable device key rates.

\section{Conclusion}

We have cast established fine-structure-assisted polarization filtering into a number-resolved source-design framework. A Gaussian pulse satisfying $\sigma\ll\hbar/\fss$ prepares both bright branches coherently, while $\hbar/\fss\lesssim T_1$ rotates the later fluorescence into the pump-orthogonal mode; at the central point, crossed detection preserves approximately half of the exactly-one output and rejects the prompt re-excitation pathway by more than two orders of magnitude in pulse-integrated $g^{(2)}(0)$. Independently, the zero-FSS scan shows that the \SI{10}{ps} Gaussian-amplitude width is the minimum-fluence sampled choice meeting $P_1\geq0.995$ and $g^{(2)}(0)\leq0.01$ for $T_1=\SI{0.8}{ns}$ and $T_2=2T_1$, with a $40.65\%$ fluence reduction relative to the optimized square pulse. Relative to ordinary one-half thinning, the crossed source retains $98.36\%$ of $P_1$ while suppressing $p_{\rm m}$ by $388.4$; in the explicit passive receiver this removes most ambiguous clicks and shifts the last positive point of the stated tagged benchmark from \SI{21.75}{dB} to \SI{46.25}{dB} on the sampled grid. The advantage is a photon-number-security benefit rather than an intrinsic QBER or indistinguishability improvement. Radiative enhancement, phonon damping, analyzer leakage, pump background, receiver assumptions, and the stated trust boundary define the scope of the design map.

\begin{acknowledgments}
A.C.D. acknowledges useful discussions with B. D. Gerardot and S. L. Bayliss. A.C.D. acknowledges support from the Royal Society (Grant No. RG\textbackslash R1\textbackslash 251474). R.H.A. acknowledges scholarship support from the Kingdom of Saudi Arabia and Najran University.
\end{acknowledgments}

\section*{Data availability}
The data supporting the findings of this study are available from the authors upon reasonable request.

\appendix

\section{Numerical implementation, validation, and simulation parameters}

The master equation and Eq.~\eqref{eq:numberresolved} are integrated with fourth-order Runge--Kutta propagation. Pulse and decay intervals use separate steps chosen to resolve the Gaussian envelope, Rabi frequency, FSS, radiative rate, and optional Overhauser frequency. Every parameter point is independent and the parameter grids are distributed deterministically over CPU threads. The final decay interval is $20/\Gamma$, after which the remaining excited population is below $3\times10^{-9}$ for the central convergence test. The time-domain trace spans the same finite collection window; the figures show only the time range needed for visual clarity.

The dimensionless map contains 28 logarithmic values of $x$ from $0.01$ to $1.2$ and 32 logarithmic values of $y$ from $0.2$ to $30$. Eleven incident areas from $0.75\pi$ to $1.25\pi$ are evaluated at every point for both intrinsic and crossed counting. For the radiative-enhancement calculations, we use $M=1,2,4,8,16$; for each value of $M$, we vary the FSS from \SI{1}{\micro\electronvolt} to \SI{30}{\micro\electronvolt} and the Gaussian width $\sigma$ from \SI{1}{ps} to \SI{40}{ps} (intensity FWHM \SI{1.665}{ps} to \SI{66.604}{ps}) using the same pulse areas. The resource comparison uses 45 control areas between $0.4\pi$ and $1.5\pi$. In Fig.~\ref{fig:familiartrace}(b), the number-resolved calculation gives the peak areas, while the autocorrelation of the simulated resonance fluorescence rate gives the peak shape. For the illustrative pulse repetition period of \SI{40}{ns}, we integrate each peak from \SI{20}{ns} before its center to \SI{20}{ns} after it. These limits fall halfway to the neighboring peaks and include the entire simulated peak.

The pulse-only scan contains two shapes, $T_1=0.4$, $0.8$, and \SI{1.6}{ns}, $T_2/T_1=0.5$, $1$, $1.5$, and $2$, and 21 areas from $0.75\pi$ to $1.25\pi$. Its common intensity-FWHM grid is $1$, $2$, $5$, $10$, $16.651$, $20$, $40$, and \SI{80}{ps}; the \SI{16.651}{ps} entry is the exact counterpart of the standard Gaussian $\sigma=\SI{10}{ps}$. The resulting $4032$ rows include $P_0$--$P_5$, peak drive, fluence, pulse-end population, Pareto membership (whether improving brightness requires sacrificing purity and vice versa, among the sampled pulses of the same shape at fixed $T_1$ and $T_2$), and purity feasibility.

The QKD input scan contains the neutral crossed source and both charged-source resource conventions, the same two pulse shapes and eight widths, and 21 control areas, giving $1008$ photon-number distributions. We vary the channel loss from $0$ to \SI{60}{dB} in steps of \SI{0.25}{dB}. At each loss, we calculate $S_0$ for the standard pulse and for the pulse that maximizes $S_0$ among those sampled.

\bibliography{references}

\begin{thebibliography}{40}%
\makeatletter
\providecommand \@ifxundefined [1]{%
 \@ifx{#1\undefined}
}%
\providecommand \@ifnum [1]{%
 \ifnum #1\expandafter \@firstoftwo
 \else \expandafter \@secondoftwo
 \fi
}%
\providecommand \@ifx [1]{%
 \ifx #1\expandafter \@firstoftwo
 \else \expandafter \@secondoftwo
 \fi
}%
\providecommand \natexlab [1]{#1}%
\providecommand \enquote  [1]{``#1''}%
\providecommand \bibnamefont  [1]{#1}%
\providecommand \bibfnamefont [1]{#1}%
\providecommand \citenamefont [1]{#1}%
\providecommand \href@noop [0]{\@secondoftwo}%
\providecommand \href [0]{\begingroup \@sanitize@url \@href}%
\providecommand \@href[1]{\@@startlink{#1}\@@href}%
\providecommand \@@href[1]{\endgroup#1\@@endlink}%
\providecommand \@sanitize@url [0]{\catcode `\\12\catcode `\$12\catcode
  `\&12\catcode `\#12\catcode `\^12\catcode `\_12\catcode `\%12\relax}%
\providecommand \@@startlink[1]{}%
\providecommand \@@endlink[0]{}%
\providecommand \url  [0]{\begingroup\@sanitize@url \@url }%
\providecommand \@url [1]{\endgroup\@href {#1}{\urlprefix }}%
\providecommand \urlprefix  [0]{URL }%
\providecommand \Eprint [0]{\href }%
\providecommand \doibase [0]{https://doi.org/}%
\providecommand \selectlanguage [0]{\@gobble}%
\providecommand \bibinfo  [0]{\@secondoftwo}%
\providecommand \bibfield  [0]{\@secondoftwo}%
\providecommand \translation [1]{[#1]}%
\providecommand \BibitemOpen [0]{}%
\providecommand \bibitemStop [0]{}%
\providecommand \bibitemNoStop [0]{.\EOS\space}%
\providecommand \EOS [0]{\spacefactor3000\relax}%
\providecommand \BibitemShut  [1]{\csname bibitem#1\endcsname}%
\let\auto@bib@innerbib\@empty
\bibitem [{\citenamefont {He}\ \emph {et~al.}(2013)\citenamefont {He},
  \citenamefont {He}, \citenamefont {Wei}, \citenamefont {Wu}, \citenamefont
  {Atat{\"u}re}, \citenamefont {Schneider}, \citenamefont {H{\"o}fling},
  \citenamefont {Kamp}, \citenamefont {Lu},\ and\ \citenamefont
  {Pan}}]{He2013}%
  \BibitemOpen
  \bibfield  {author} {\bibinfo {author} {\bibfnamefont {Y.-M.}\ \bibnamefont
  {He}}, \bibinfo {author} {\bibfnamefont {Y.}~\bibnamefont {He}}, \bibinfo
  {author} {\bibfnamefont {Y.-J.}\ \bibnamefont {Wei}}, \bibinfo {author}
  {\bibfnamefont {D.}~\bibnamefont {Wu}}, \bibinfo {author} {\bibfnamefont
  {M.}~\bibnamefont {Atat{\"u}re}}, \bibinfo {author} {\bibfnamefont
  {C.}~\bibnamefont {Schneider}}, \bibinfo {author} {\bibfnamefont
  {S.}~\bibnamefont {H{\"o}fling}}, \bibinfo {author} {\bibfnamefont
  {M.}~\bibnamefont {Kamp}}, \bibinfo {author} {\bibfnamefont {C.-Y.}\
  \bibnamefont {Lu}},\ and\ \bibinfo {author} {\bibfnamefont {J.-W.}\
  \bibnamefont {Pan}},\ }\bibfield  {title} {\bibinfo {title} {On-demand
  semiconductor single-photon source with near-unity indistinguishability},\
  }\href {https://doi.org/10.1038/nnano.2012.262} {\bibfield  {journal}
  {\bibinfo  {journal} {Nature Nanotechnology}\ }\textbf {\bibinfo {volume}
  {8}},\ \bibinfo {pages} {213} (\bibinfo {year} {2013})}\BibitemShut {NoStop}%
\bibitem [{\citenamefont {Somaschi}\ \emph {et~al.}(2016)\citenamefont
  {Somaschi}, \citenamefont {Giesz}, \citenamefont {De~Santis}, \citenamefont
  {Loredo}, \citenamefont {Almeida}, \citenamefont {Hornecker}, \citenamefont
  {Portalupi}, \citenamefont {Grange}, \citenamefont {Ant{\'o}n}, \citenamefont
  {Demory}, \citenamefont {G{\'o}mez}, \citenamefont {Sagnes}, \citenamefont
  {Lanzillotti-Kimura}, \citenamefont {Lema{\^i}tre}, \citenamefont {Auffeves},
  \citenamefont {White}, \citenamefont {Lanco},\ and\ \citenamefont
  {Senellart}}]{Somaschi2016}%
  \BibitemOpen
  \bibfield  {author} {\bibinfo {author} {\bibfnamefont {N.}~\bibnamefont
  {Somaschi}}, \bibinfo {author} {\bibfnamefont {V.}~\bibnamefont {Giesz}},
  \bibinfo {author} {\bibfnamefont {L.}~\bibnamefont {De~Santis}}, \bibinfo
  {author} {\bibfnamefont {J.~C.}\ \bibnamefont {Loredo}}, \bibinfo {author}
  {\bibfnamefont {M.~P.}\ \bibnamefont {Almeida}}, \bibinfo {author}
  {\bibfnamefont {G.}~\bibnamefont {Hornecker}}, \bibinfo {author}
  {\bibfnamefont {S.~L.}\ \bibnamefont {Portalupi}}, \bibinfo {author}
  {\bibfnamefont {T.}~\bibnamefont {Grange}}, \bibinfo {author} {\bibfnamefont
  {C.}~\bibnamefont {Ant{\'o}n}}, \bibinfo {author} {\bibfnamefont
  {J.}~\bibnamefont {Demory}}, \bibinfo {author} {\bibfnamefont
  {C.}~\bibnamefont {G{\'o}mez}}, \bibinfo {author} {\bibfnamefont
  {I.}~\bibnamefont {Sagnes}}, \bibinfo {author} {\bibfnamefont {N.~D.}\
  \bibnamefont {Lanzillotti-Kimura}}, \bibinfo {author} {\bibfnamefont
  {A.}~\bibnamefont {Lema{\^i}tre}}, \bibinfo {author} {\bibfnamefont
  {A.}~\bibnamefont {Auffeves}}, \bibinfo {author} {\bibfnamefont {A.~G.}\
  \bibnamefont {White}}, \bibinfo {author} {\bibfnamefont {L.}~\bibnamefont
  {Lanco}},\ and\ \bibinfo {author} {\bibfnamefont {P.}~\bibnamefont
  {Senellart}},\ }\bibfield  {title} {\bibinfo {title} {Near-optimal
  single-photon sources in the solid state},\ }\href
  {https://doi.org/10.1038/nphoton.2016.23} {\bibfield  {journal} {\bibinfo
  {journal} {Nature Photonics}\ }\textbf {\bibinfo {volume} {10}},\ \bibinfo
  {pages} {340} (\bibinfo {year} {2016})}\BibitemShut {NoStop}%
\bibitem [{\citenamefont {Ding}\ \emph {et~al.}(2016)\citenamefont {Ding},
  \citenamefont {He}, \citenamefont {Duan}, \citenamefont {Gregersen},
  \citenamefont {Chen}, \citenamefont {Unsleber}, \citenamefont {Maier},
  \citenamefont {Schneider}, \citenamefont {Kamp}, \citenamefont {H{\"o}fling},
  \citenamefont {Lu},\ and\ \citenamefont {Pan}}]{Ding2016}%
  \BibitemOpen
  \bibfield  {author} {\bibinfo {author} {\bibfnamefont {X.}~\bibnamefont
  {Ding}}, \bibinfo {author} {\bibfnamefont {Y.}~\bibnamefont {He}}, \bibinfo
  {author} {\bibfnamefont {Z.-C.}\ \bibnamefont {Duan}}, \bibinfo {author}
  {\bibfnamefont {N.}~\bibnamefont {Gregersen}}, \bibinfo {author}
  {\bibfnamefont {M.-C.}\ \bibnamefont {Chen}}, \bibinfo {author}
  {\bibfnamefont {S.}~\bibnamefont {Unsleber}}, \bibinfo {author}
  {\bibfnamefont {S.}~\bibnamefont {Maier}}, \bibinfo {author} {\bibfnamefont
  {C.}~\bibnamefont {Schneider}}, \bibinfo {author} {\bibfnamefont
  {M.}~\bibnamefont {Kamp}}, \bibinfo {author} {\bibfnamefont {S.}~\bibnamefont
  {H{\"o}fling}}, \bibinfo {author} {\bibfnamefont {C.-Y.}\ \bibnamefont
  {Lu}},\ and\ \bibinfo {author} {\bibfnamefont {J.-W.}\ \bibnamefont {Pan}},\
  }\bibfield  {title} {\bibinfo {title} {On-demand single photons with high
  extraction efficiency and near-unity indistinguishability from a resonantly
  driven quantum dot in a micropillar},\ }\href
  {https://doi.org/10.1103/PhysRevLett.116.020401} {\bibfield  {journal}
  {\bibinfo  {journal} {Physical Review Letters}\ }\textbf {\bibinfo {volume}
  {116}},\ \bibinfo {pages} {020401} (\bibinfo {year} {2016})}\BibitemShut
  {NoStop}%
\bibitem [{\citenamefont {Senellart}\ \emph {et~al.}(2017)\citenamefont
  {Senellart}, \citenamefont {Solomon},\ and\ \citenamefont
  {White}}]{Senellart2017}%
  \BibitemOpen
  \bibfield  {author} {\bibinfo {author} {\bibfnamefont {P.}~\bibnamefont
  {Senellart}}, \bibinfo {author} {\bibfnamefont {G.}~\bibnamefont {Solomon}},\
  and\ \bibinfo {author} {\bibfnamefont {A.}~\bibnamefont {White}},\ }\bibfield
   {title} {\bibinfo {title} {High-performance semiconductor quantum-dot
  single-photon sources},\ }\href {https://doi.org/10.1038/nnano.2017.218}
  {\bibfield  {journal} {\bibinfo  {journal} {Nature Nanotechnology}\ }\textbf
  {\bibinfo {volume} {12}},\ \bibinfo {pages} {1026} (\bibinfo {year}
  {2017})}\BibitemShut {NoStop}%
\bibitem [{\citenamefont {Chen}\ \emph {et~al.}(2017)\citenamefont {Chen},
  \citenamefont {Lander}, \citenamefont {Solomon},\ and\ \citenamefont
  {Flagg}}]{Chen2017}%
  \BibitemOpen
  \bibfield  {author} {\bibinfo {author} {\bibfnamefont {D.}~\bibnamefont
  {Chen}}, \bibinfo {author} {\bibfnamefont {G.~R.}\ \bibnamefont {Lander}},
  \bibinfo {author} {\bibfnamefont {G.~S.}\ \bibnamefont {Solomon}},\ and\
  \bibinfo {author} {\bibfnamefont {E.~B.}\ \bibnamefont {Flagg}},\ }\bibfield
  {title} {\bibinfo {title} {Polarization-dependent interference of coherent
  scattering from orthogonal dipole moments of a resonantly excited quantum
  dot},\ }\href {https://doi.org/10.1103/PhysRevLett.118.037401} {\bibfield
  {journal} {\bibinfo  {journal} {Physical Review Letters}\ }\textbf {\bibinfo
  {volume} {118}},\ \bibinfo {pages} {037401} (\bibinfo {year}
  {2017})}\BibitemShut {NoStop}%
\bibitem [{\citenamefont {Dada}\ \emph {et~al.}(2017)\citenamefont {Dada},
  \citenamefont {Santana}, \citenamefont {Koutroumanis}, \citenamefont {Ma},
  \citenamefont {Park}, \citenamefont {Song},\ and\ \citenamefont
  {Gerardot}}]{Dada2017}%
  \BibitemOpen
  \bibfield  {author} {\bibinfo {author} {\bibfnamefont {A.~C.}\ \bibnamefont
  {Dada}}, \bibinfo {author} {\bibfnamefont {T.~S.}\ \bibnamefont {Santana}},
  \bibinfo {author} {\bibfnamefont {A.}~\bibnamefont {Koutroumanis}}, \bibinfo
  {author} {\bibfnamefont {Y.}~\bibnamefont {Ma}}, \bibinfo {author}
  {\bibfnamefont {S.-I.}\ \bibnamefont {Park}}, \bibinfo {author}
  {\bibfnamefont {J.}~\bibnamefont {Song}},\ and\ \bibinfo {author}
  {\bibfnamefont {B.~D.}\ \bibnamefont {Gerardot}},\ }\bibfield  {title}
  {\bibinfo {title} {Experimental triple-slit interference in a strongly driven
  v-type artificial atom},\ }\href {https://doi.org/10.1103/PhysRevB.96.081404}
  {\bibfield  {journal} {\bibinfo  {journal} {Physical Review B}\ }\textbf
  {\bibinfo {volume} {96}},\ \bibinfo {pages} {081404(R)} (\bibinfo {year}
  {2017})}\BibitemShut {NoStop}%
\bibitem [{\citenamefont {Benson}\ \emph {et~al.}(2000)\citenamefont {Benson},
  \citenamefont {Santori}, \citenamefont {Pelton},\ and\ \citenamefont
  {Yamamoto}}]{Benson2000}%
  \BibitemOpen
  \bibfield  {author} {\bibinfo {author} {\bibfnamefont {O.}~\bibnamefont
  {Benson}}, \bibinfo {author} {\bibfnamefont {C.}~\bibnamefont {Santori}},
  \bibinfo {author} {\bibfnamefont {M.}~\bibnamefont {Pelton}},\ and\ \bibinfo
  {author} {\bibfnamefont {Y.}~\bibnamefont {Yamamoto}},\ }\bibfield  {title}
  {\bibinfo {title} {Regulated and entangled photons from a single quantum
  dot},\ }\href {https://doi.org/10.1103/PhysRevLett.84.2513} {\bibfield
  {journal} {\bibinfo  {journal} {Physical Review Letters}\ }\textbf {\bibinfo
  {volume} {84}},\ \bibinfo {pages} {2513} (\bibinfo {year}
  {2000})}\BibitemShut {NoStop}%
\bibitem [{\citenamefont {Stevenson}\ \emph {et~al.}(2006)\citenamefont
  {Stevenson}, \citenamefont {Young}, \citenamefont {Atkinson}, \citenamefont
  {Cooper}, \citenamefont {Ritchie},\ and\ \citenamefont
  {Shields}}]{Stevenson2006}%
  \BibitemOpen
  \bibfield  {author} {\bibinfo {author} {\bibfnamefont {R.~M.}\ \bibnamefont
  {Stevenson}}, \bibinfo {author} {\bibfnamefont {R.~J.}\ \bibnamefont
  {Young}}, \bibinfo {author} {\bibfnamefont {P.}~\bibnamefont {Atkinson}},
  \bibinfo {author} {\bibfnamefont {K.}~\bibnamefont {Cooper}}, \bibinfo
  {author} {\bibfnamefont {D.~A.}\ \bibnamefont {Ritchie}},\ and\ \bibinfo
  {author} {\bibfnamefont {A.~J.}\ \bibnamefont {Shields}},\ }\bibfield
  {title} {\bibinfo {title} {A semiconductor source of triggered entangled
  photon pairs},\ }\href {https://doi.org/10.1038/nature04446} {\bibfield
  {journal} {\bibinfo  {journal} {Nature}\ }\textbf {\bibinfo {volume} {439}},\
  \bibinfo {pages} {179} (\bibinfo {year} {2006})}\BibitemShut {NoStop}%
\bibitem [{\citenamefont {Trotta}\ \emph {et~al.}(2014)\citenamefont {Trotta},
  \citenamefont {Wildmann}, \citenamefont {Zallo}, \citenamefont {Schmidt},\
  and\ \citenamefont {Rastelli}}]{Trotta2014}%
  \BibitemOpen
  \bibfield  {author} {\bibinfo {author} {\bibfnamefont {R.}~\bibnamefont
  {Trotta}}, \bibinfo {author} {\bibfnamefont {J.~S.}\ \bibnamefont
  {Wildmann}}, \bibinfo {author} {\bibfnamefont {E.}~\bibnamefont {Zallo}},
  \bibinfo {author} {\bibfnamefont {O.~G.}\ \bibnamefont {Schmidt}},\ and\
  \bibinfo {author} {\bibfnamefont {A.}~\bibnamefont {Rastelli}},\ }\bibfield
  {title} {\bibinfo {title} {Highly entangled photons from hybrid
  piezoelectric-semiconductor quantum dot devices},\ }\href
  {https://doi.org/10.1021/nl501057v} {\bibfield  {journal} {\bibinfo
  {journal} {Nano Letters}\ }\textbf {\bibinfo {volume} {14}},\ \bibinfo
  {pages} {3439} (\bibinfo {year} {2014})}\BibitemShut {NoStop}%
\bibitem [{\citenamefont {Ollivier}\ \emph {et~al.}(2021)\citenamefont
  {Ollivier}, \citenamefont {Thomas}, \citenamefont {Wein}, \citenamefont
  {Maillette~de Buy~Wenniger}, \citenamefont {Coste}, \citenamefont {Loredo},
  \citenamefont {Somaschi}, \citenamefont {Harouri}, \citenamefont
  {Lema{\^i}tre}, \citenamefont {Sagnes}, \citenamefont {Lanco}, \citenamefont
  {Simon}, \citenamefont {Anton}, \citenamefont {Krebs},\ and\ \citenamefont
  {Senellart}}]{Ollivier2021HOM}%
  \BibitemOpen
  \bibfield  {author} {\bibinfo {author} {\bibfnamefont {H.}~\bibnamefont
  {Ollivier}}, \bibinfo {author} {\bibfnamefont {S.~E.}\ \bibnamefont
  {Thomas}}, \bibinfo {author} {\bibfnamefont {S.~C.}\ \bibnamefont {Wein}},
  \bibinfo {author} {\bibfnamefont {I.}~\bibnamefont {Maillette~de
  Buy~Wenniger}}, \bibinfo {author} {\bibfnamefont {N.}~\bibnamefont {Coste}},
  \bibinfo {author} {\bibfnamefont {J.~C.}\ \bibnamefont {Loredo}}, \bibinfo
  {author} {\bibfnamefont {N.}~\bibnamefont {Somaschi}}, \bibinfo {author}
  {\bibfnamefont {A.}~\bibnamefont {Harouri}}, \bibinfo {author} {\bibfnamefont
  {A.}~\bibnamefont {Lema{\^i}tre}}, \bibinfo {author} {\bibfnamefont
  {I.}~\bibnamefont {Sagnes}}, \bibinfo {author} {\bibfnamefont
  {L.}~\bibnamefont {Lanco}}, \bibinfo {author} {\bibfnamefont
  {C.}~\bibnamefont {Simon}}, \bibinfo {author} {\bibfnamefont
  {C.}~\bibnamefont {Anton}}, \bibinfo {author} {\bibfnamefont
  {O.}~\bibnamefont {Krebs}},\ and\ \bibinfo {author} {\bibfnamefont
  {P.}~\bibnamefont {Senellart}},\ }\bibfield  {title} {\bibinfo {title}
  {Hong--ou--mandel interference with imperfect single photon sources},\ }\href
  {https://doi.org/10.1103/PhysRevLett.126.063602} {\bibfield  {journal}
  {\bibinfo  {journal} {Physical Review Letters}\ }\textbf {\bibinfo {volume}
  {126}},\ \bibinfo {pages} {063602} (\bibinfo {year} {2021})}\BibitemShut
  {NoStop}%
\bibitem [{\citenamefont {Hanschke}\ \emph {et~al.}(2018)\citenamefont
  {Hanschke}, \citenamefont {Fischer}, \citenamefont {Appel}, \citenamefont
  {Lukin}, \citenamefont {Wierzbowski}, \citenamefont {Sun}, \citenamefont
  {Trivedi}, \citenamefont {Vu\v{c}kovi\'c}, \citenamefont {Finley},\ and\
  \citenamefont {M\"uller}}]{Hanschke2018}%
  \BibitemOpen
  \bibfield  {author} {\bibinfo {author} {\bibfnamefont {L.}~\bibnamefont
  {Hanschke}}, \bibinfo {author} {\bibfnamefont {K.~A.}\ \bibnamefont
  {Fischer}}, \bibinfo {author} {\bibfnamefont {S.}~\bibnamefont {Appel}},
  \bibinfo {author} {\bibfnamefont {D.}~\bibnamefont {Lukin}}, \bibinfo
  {author} {\bibfnamefont {J.}~\bibnamefont {Wierzbowski}}, \bibinfo {author}
  {\bibfnamefont {S.}~\bibnamefont {Sun}}, \bibinfo {author} {\bibfnamefont
  {R.}~\bibnamefont {Trivedi}}, \bibinfo {author} {\bibfnamefont
  {J.}~\bibnamefont {Vu\v{c}kovi\'c}}, \bibinfo {author} {\bibfnamefont
  {J.~J.}\ \bibnamefont {Finley}},\ and\ \bibinfo {author} {\bibfnamefont
  {K.}~\bibnamefont {M\"uller}},\ }\bibfield  {title} {\bibinfo {title}
  {Quantum dot single-photon sources with ultra-low multi-photon probability},\
  }\href {https://doi.org/10.1038/s41534-018-0092-0} {\bibfield  {journal}
  {\bibinfo  {journal} {npj Quantum Information}\ }\textbf {\bibinfo {volume}
  {4}},\ \bibinfo {pages} {43} (\bibinfo {year} {2018})}\BibitemShut {NoStop}%
\bibitem [{\citenamefont {Gustin}\ and\ \citenamefont
  {Hughes}(2018)}]{Gustin2018}%
  \BibitemOpen
  \bibfield  {author} {\bibinfo {author} {\bibfnamefont {C.}~\bibnamefont
  {Gustin}}\ and\ \bibinfo {author} {\bibfnamefont {S.}~\bibnamefont
  {Hughes}},\ }\bibfield  {title} {\bibinfo {title} {Pulsed excitation dynamics
  in quantum-dot-cavity systems: Limits to optimizing the fidelity of on-demand
  single-photon sources},\ }\href {https://doi.org/10.1103/PhysRevB.98.045309}
  {\bibfield  {journal} {\bibinfo  {journal} {Physical Review B}\ }\textbf
  {\bibinfo {volume} {98}},\ \bibinfo {pages} {045309} (\bibinfo {year}
  {2018})}\BibitemShut {NoStop}%
\bibitem [{\citenamefont {Gustin}\ and\ \citenamefont
  {Hughes}(2020)}]{Gustin2020}%
  \BibitemOpen
  \bibfield  {author} {\bibinfo {author} {\bibfnamefont {C.}~\bibnamefont
  {Gustin}}\ and\ \bibinfo {author} {\bibfnamefont {S.}~\bibnamefont
  {Hughes}},\ }\bibfield  {title} {\bibinfo {title} {Efficient pulse-excitation
  techniques for single photon sources from quantum dots in optical cavities},\
  }\href {https://doi.org/10.1002/qute.201900073} {\bibfield  {journal}
  {\bibinfo  {journal} {Advanced Quantum Technologies}\ }\textbf {\bibinfo
  {volume} {3}},\ \bibinfo {pages} {1900073} (\bibinfo {year}
  {2020})}\BibitemShut {NoStop}%
\bibitem [{\citenamefont {Malein}\ \emph {et~al.}(2016)\citenamefont {Malein},
  \citenamefont {Zopf}, \citenamefont {Dada}, \citenamefont {Mathew},
  \citenamefont {Hoggarth}, \citenamefont {Clarke},\ and\ \citenamefont
  {Gerardot}}]{Malein2016}%
  \BibitemOpen
  \bibfield  {author} {\bibinfo {author} {\bibfnamefont {R.~N.~E.}\
  \bibnamefont {Malein}}, \bibinfo {author} {\bibfnamefont {M.}~\bibnamefont
  {Zopf}}, \bibinfo {author} {\bibfnamefont {A.~C.}\ \bibnamefont {Dada}},
  \bibinfo {author} {\bibfnamefont {R.}~\bibnamefont {Mathew}}, \bibinfo
  {author} {\bibfnamefont {R.~A.}\ \bibnamefont {Hoggarth}}, \bibinfo {author}
  {\bibfnamefont {E.}~\bibnamefont {Clarke}},\ and\ \bibinfo {author}
  {\bibfnamefont {B.~D.}\ \bibnamefont {Gerardot}},\ }\bibfield  {title}
  {\bibinfo {title} {Screening nuclear field fluctuations in quantum dots for
  indistinguishable photon generation},\ }\href
  {https://doi.org/10.1103/PhysRevLett.116.257401} {\bibfield  {journal}
  {\bibinfo  {journal} {Physical Review Letters}\ }\textbf {\bibinfo {volume}
  {116}},\ \bibinfo {pages} {257401} (\bibinfo {year} {2016})}\BibitemShut
  {NoStop}%
\bibitem [{\citenamefont {Wang}\ \emph {et~al.}(2019)\citenamefont {Wang},
  \citenamefont {He}, \citenamefont {Chung}, \citenamefont {Hu}, \citenamefont
  {Yu}, \citenamefont {Chen}, \citenamefont {Ding}, \citenamefont {Chen},
  \citenamefont {Qin}, \citenamefont {Yang}, \citenamefont {Liu}, \citenamefont
  {Duan}, \citenamefont {Li}, \citenamefont {Gerhardt}, \citenamefont
  {Winkler}, \citenamefont {Jurkat}, \citenamefont {Wang}, \citenamefont
  {Gregersen}, \citenamefont {Huo}, \citenamefont {Dai}, \citenamefont {Yu},
  \citenamefont {H{\"o}fling}, \citenamefont {Lu},\ and\ \citenamefont
  {Pan}}]{Wang2019}%
  \BibitemOpen
  \bibfield  {author} {\bibinfo {author} {\bibfnamefont {H.}~\bibnamefont
  {Wang}}, \bibinfo {author} {\bibfnamefont {Y.-M.}\ \bibnamefont {He}},
  \bibinfo {author} {\bibfnamefont {T.-H.}\ \bibnamefont {Chung}}, \bibinfo
  {author} {\bibfnamefont {H.}~\bibnamefont {Hu}}, \bibinfo {author}
  {\bibfnamefont {Y.}~\bibnamefont {Yu}}, \bibinfo {author} {\bibfnamefont
  {S.}~\bibnamefont {Chen}}, \bibinfo {author} {\bibfnamefont {X.}~\bibnamefont
  {Ding}}, \bibinfo {author} {\bibfnamefont {M.-C.}\ \bibnamefont {Chen}},
  \bibinfo {author} {\bibfnamefont {J.}~\bibnamefont {Qin}}, \bibinfo {author}
  {\bibfnamefont {X.}~\bibnamefont {Yang}}, \bibinfo {author} {\bibfnamefont
  {R.-Z.}\ \bibnamefont {Liu}}, \bibinfo {author} {\bibfnamefont {Z.-C.}\
  \bibnamefont {Duan}}, \bibinfo {author} {\bibfnamefont {J.-P.}\ \bibnamefont
  {Li}}, \bibinfo {author} {\bibfnamefont {S.}~\bibnamefont {Gerhardt}},
  \bibinfo {author} {\bibfnamefont {K.}~\bibnamefont {Winkler}}, \bibinfo
  {author} {\bibfnamefont {J.}~\bibnamefont {Jurkat}}, \bibinfo {author}
  {\bibfnamefont {L.-J.}\ \bibnamefont {Wang}}, \bibinfo {author}
  {\bibfnamefont {N.}~\bibnamefont {Gregersen}}, \bibinfo {author}
  {\bibfnamefont {Y.-H.}\ \bibnamefont {Huo}}, \bibinfo {author} {\bibfnamefont
  {Q.}~\bibnamefont {Dai}}, \bibinfo {author} {\bibfnamefont {S.}~\bibnamefont
  {Yu}}, \bibinfo {author} {\bibfnamefont {S.}~\bibnamefont {H{\"o}fling}},
  \bibinfo {author} {\bibfnamefont {C.-Y.}\ \bibnamefont {Lu}},\ and\ \bibinfo
  {author} {\bibfnamefont {J.-W.}\ \bibnamefont {Pan}},\ }\bibfield  {title}
  {\bibinfo {title} {Towards optimal single-photon sources from polarized
  microcavities},\ }\href {https://doi.org/10.1038/s41566-019-0494-3}
  {\bibfield  {journal} {\bibinfo  {journal} {Nature Photonics}\ }\textbf
  {\bibinfo {volume} {13}},\ \bibinfo {pages} {770} (\bibinfo {year}
  {2019})}\BibitemShut {NoStop}%
\bibitem [{\citenamefont {Vannucci}\ and\ \citenamefont
  {Gregersen}(2026)}]{Vannucci2026}%
  \BibitemOpen
  \bibfield  {author} {\bibinfo {author} {\bibfnamefont {L.}~\bibnamefont
  {Vannucci}}\ and\ \bibinfo {author} {\bibfnamefont {N.}~\bibnamefont
  {Gregersen}},\ }\bibfield  {title} {\bibinfo {title} {Theory of single-photon
  emission from neutral and charged excitons in a polarization-selective
  cavity},\ }\href {https://doi.org/10.1088/2633-4356/ae600b} {\bibfield
  {journal} {\bibinfo  {journal} {Materials for Quantum Technology}\ }\textbf
  {\bibinfo {volume} {6}},\ \bibinfo {pages} {025001} (\bibinfo {year}
  {2026})}\BibitemShut {NoStop}%
\bibitem [{\citenamefont {Cohen-Tannoudji}\ \emph {et~al.}(1992)\citenamefont
  {Cohen-Tannoudji}, \citenamefont {Dupont-Roc},\ and\ \citenamefont
  {Grynberg}}]{CohenTannoudji1992}%
  \BibitemOpen
  \bibfield  {author} {\bibinfo {author} {\bibfnamefont {C.}~\bibnamefont
  {Cohen-Tannoudji}}, \bibinfo {author} {\bibfnamefont {J.}~\bibnamefont
  {Dupont-Roc}},\ and\ \bibinfo {author} {\bibfnamefont {G.}~\bibnamefont
  {Grynberg}},\ }\href@noop {} {\emph {\bibinfo {title} {Atom--Photon
  Interactions: Basic Processes and Applications}}}\ (\bibinfo  {publisher}
  {Wiley},\ \bibinfo {address} {New York},\ \bibinfo {year} {1992})\BibitemShut
  {NoStop}%
\bibitem [{\citenamefont {Fox}(2006)}]{Fox2006}%
  \BibitemOpen
  \bibfield  {author} {\bibinfo {author} {\bibfnamefont {M.}~\bibnamefont
  {Fox}},\ }\href {https://doi.org/10.1093/oso/9780198566724.001.0001} {\emph
  {\bibinfo {title} {Quantum Optics: An Introduction}}},\ Oxford Master Series
  in Physics\ (\bibinfo  {publisher} {Oxford University Press},\ \bibinfo
  {address} {Oxford},\ \bibinfo {year} {2006})\BibitemShut {NoStop}%
\bibitem [{\citenamefont {Breuer}\ and\ \citenamefont
  {Petruccione}(2002)}]{BreuerPetruccione2002}%
  \BibitemOpen
  \bibfield  {author} {\bibinfo {author} {\bibfnamefont {H.-P.}\ \bibnamefont
  {Breuer}}\ and\ \bibinfo {author} {\bibfnamefont {F.}~\bibnamefont
  {Petruccione}},\ }\href@noop {} {\emph {\bibinfo {title} {The Theory of Open
  Quantum Systems}}}\ (\bibinfo  {publisher} {Oxford University Press},\
  \bibinfo {address} {Oxford},\ \bibinfo {year} {2002})\BibitemShut {NoStop}%
\bibitem [{\citenamefont {Nazir}\ and\ \citenamefont
  {McCutcheon}(2016)}]{NazirMcCutcheon2016}%
  \BibitemOpen
  \bibfield  {author} {\bibinfo {author} {\bibfnamefont {A.}~\bibnamefont
  {Nazir}}\ and\ \bibinfo {author} {\bibfnamefont {D.~P.~S.}\ \bibnamefont
  {McCutcheon}},\ }\bibfield  {title} {\bibinfo {title} {Modelling
  exciton--phonon interactions in optically driven quantum dots},\ }\href
  {https://doi.org/10.1088/0953-8984/28/10/103002} {\bibfield  {journal}
  {\bibinfo  {journal} {Journal of Physics: Condensed Matter}\ }\textbf
  {\bibinfo {volume} {28}},\ \bibinfo {pages} {103002} (\bibinfo {year}
  {2016})}\BibitemShut {NoStop}%
\bibitem [{\citenamefont {Gorini}\ \emph {et~al.}(1976)\citenamefont {Gorini},
  \citenamefont {Kossakowski},\ and\ \citenamefont {Sudarshan}}]{Gorini1976}%
  \BibitemOpen
  \bibfield  {author} {\bibinfo {author} {\bibfnamefont {V.}~\bibnamefont
  {Gorini}}, \bibinfo {author} {\bibfnamefont {A.}~\bibnamefont
  {Kossakowski}},\ and\ \bibinfo {author} {\bibfnamefont {E.~C.~G.}\
  \bibnamefont {Sudarshan}},\ }\bibfield  {title} {\bibinfo {title} {Completely
  positive dynamical semigroups of {$N$}-level systems},\ }\href
  {https://doi.org/10.1063/1.522979} {\bibfield  {journal} {\bibinfo  {journal}
  {Journal of Mathematical Physics}\ }\textbf {\bibinfo {volume} {17}},\
  \bibinfo {pages} {821} (\bibinfo {year} {1976})}\BibitemShut {NoStop}%
\bibitem [{\citenamefont {Lindblad}(1976)}]{Lindblad1976}%
  \BibitemOpen
  \bibfield  {author} {\bibinfo {author} {\bibfnamefont {G.}~\bibnamefont
  {Lindblad}},\ }\bibfield  {title} {\bibinfo {title} {On the generators of
  quantum dynamical semigroups},\ }\href {https://doi.org/10.1007/BF01608499}
  {\bibfield  {journal} {\bibinfo  {journal} {Communications in Mathematical
  Physics}\ }\textbf {\bibinfo {volume} {48}},\ \bibinfo {pages} {119}
  (\bibinfo {year} {1976})}\BibitemShut {NoStop}%
\bibitem [{\citenamefont {Carmichael}(1993)}]{Carmichael1993}%
  \BibitemOpen
  \bibfield  {author} {\bibinfo {author} {\bibfnamefont {H.~J.}\ \bibnamefont
  {Carmichael}},\ }\href {https://doi.org/10.1007/978-3-540-47620-7} {\emph
  {\bibinfo {title} {An Open Systems Approach to Quantum Optics}}},\ \bibinfo
  {series} {Lecture Notes in Physics Monographs}, Vol.~\bibinfo {volume} {18}\
  (\bibinfo  {publisher} {Springer},\ \bibinfo {address} {Berlin},\ \bibinfo
  {year} {1993})\BibitemShut {NoStop}%
\bibitem [{\citenamefont {Plenio}\ and\ \citenamefont
  {Knight}(1998)}]{PlenioKnight1998}%
  \BibitemOpen
  \bibfield  {author} {\bibinfo {author} {\bibfnamefont {M.~B.}\ \bibnamefont
  {Plenio}}\ and\ \bibinfo {author} {\bibfnamefont {P.~L.}\ \bibnamefont
  {Knight}},\ }\bibfield  {title} {\bibinfo {title} {The quantum-jump approach
  to dissipative dynamics in quantum optics},\ }\href
  {https://doi.org/10.1103/RevModPhys.70.101} {\bibfield  {journal} {\bibinfo
  {journal} {Reviews of Modern Physics}\ }\textbf {\bibinfo {volume} {70}},\
  \bibinfo {pages} {101} (\bibinfo {year} {1998})}\BibitemShut {NoStop}%
\bibitem [{\citenamefont {Mandel}\ and\ \citenamefont
  {Wolf}(1995)}]{MandelWolf1995}%
  \BibitemOpen
  \bibfield  {author} {\bibinfo {author} {\bibfnamefont {L.}~\bibnamefont
  {Mandel}}\ and\ \bibinfo {author} {\bibfnamefont {E.}~\bibnamefont {Wolf}},\
  }\href@noop {} {\emph {\bibinfo {title} {Optical Coherence and Quantum
  Optics}}}\ (\bibinfo  {publisher} {Cambridge University Press},\ \bibinfo
  {address} {Cambridge},\ \bibinfo {year} {1995})\BibitemShut {NoStop}%
\bibitem [{\citenamefont {Born}\ and\ \citenamefont
  {Wolf}(1999)}]{BornWolf1999}%
  \BibitemOpen
  \bibfield  {author} {\bibinfo {author} {\bibfnamefont {M.}~\bibnamefont
  {Born}}\ and\ \bibinfo {author} {\bibfnamefont {E.}~\bibnamefont {Wolf}},\
  }\href {https://doi.org/10.1017/CBO9781139644181} {\emph {\bibinfo {title}
  {Principles of Optics: Electromagnetic Theory of Propagation, Interference
  and Diffraction of Light}}},\ \bibinfo {edition} {7th}\ ed.\ (\bibinfo
  {publisher} {Cambridge University Press},\ \bibinfo {address} {Cambridge},\
  \bibinfo {year} {1999})\BibitemShut {NoStop}%
\bibitem [{\citenamefont {Warburton}(2013)}]{Warburton2013}%
  \BibitemOpen
  \bibfield  {author} {\bibinfo {author} {\bibfnamefont {R.~J.}\ \bibnamefont
  {Warburton}},\ }\bibfield  {title} {\bibinfo {title} {Single spins in
  self-assembled quantum dots},\ }\href {https://doi.org/10.1038/nmat3585}
  {\bibfield  {journal} {\bibinfo  {journal} {Nature Materials}\ }\textbf
  {\bibinfo {volume} {12}},\ \bibinfo {pages} {483} (\bibinfo {year}
  {2013})}\BibitemShut {NoStop}%
\bibitem [{\citenamefont {Urbaszek}\ \emph {et~al.}(2013)\citenamefont
  {Urbaszek}, \citenamefont {Marie}, \citenamefont {Amand}, \citenamefont
  {Krebs}, \citenamefont {Voisin}, \citenamefont {Maletinsky}, \citenamefont
  {H{"o}gele},\ and\ \citenamefont {Imamo{\u{g}}lu}}]{Urbaszek2013}%
  \BibitemOpen
  \bibfield  {author} {\bibinfo {author} {\bibfnamefont {B.}~\bibnamefont
  {Urbaszek}}, \bibinfo {author} {\bibfnamefont {X.}~\bibnamefont {Marie}},
  \bibinfo {author} {\bibfnamefont {T.}~\bibnamefont {Amand}}, \bibinfo
  {author} {\bibfnamefont {O.}~\bibnamefont {Krebs}}, \bibinfo {author}
  {\bibfnamefont {P.}~\bibnamefont {Voisin}}, \bibinfo {author} {\bibfnamefont
  {P.}~\bibnamefont {Maletinsky}}, \bibinfo {author} {\bibfnamefont
  {A.}~\bibnamefont {H{"o}gele}},\ and\ \bibinfo {author} {\bibfnamefont
  {A.}~\bibnamefont {Imamo{\u{g}}lu}},\ }\bibfield  {title} {\bibinfo {title}
  {Nuclear spin physics in quantum dots: An optical investigation},\ }\href
  {https://doi.org/10.1103/RevModPhys.85.79} {\bibfield  {journal} {\bibinfo
  {journal} {Reviews of Modern Physics}\ }\textbf {\bibinfo {volume} {85}},\
  \bibinfo {pages} {79} (\bibinfo {year} {2013})}\BibitemShut {NoStop}%
\bibitem [{\citenamefont {Bennett}\ and\ \citenamefont
  {Brassard}(1984)}]{Bennett1984}%
  \BibitemOpen
  \bibfield  {author} {\bibinfo {author} {\bibfnamefont {C.~H.}\ \bibnamefont
  {Bennett}}\ and\ \bibinfo {author} {\bibfnamefont {G.}~\bibnamefont
  {Brassard}},\ }\bibfield  {title} {\bibinfo {title} {Quantum cryptography:
  Public key distribution and coin tossing},\ }in\ \href@noop {} {\emph
  {\bibinfo {booktitle} {Proceedings of the IEEE International Conference on
  Computers, Systems and Signal Processing}}}\ (\bibinfo {address} {Bangalore,
  India},\ \bibinfo {year} {1984})\ pp.\ \bibinfo {pages}
  {175--179}\BibitemShut {NoStop}%
\bibitem [{\citenamefont {Gottesman}\ \emph {et~al.}(2004)\citenamefont
  {Gottesman}, \citenamefont {Lo}, \citenamefont {L{\"u}tkenhaus},\ and\
  \citenamefont {Preskill}}]{Gottesman2004}%
  \BibitemOpen
  \bibfield  {author} {\bibinfo {author} {\bibfnamefont {D.}~\bibnamefont
  {Gottesman}}, \bibinfo {author} {\bibfnamefont {H.-K.}\ \bibnamefont {Lo}},
  \bibinfo {author} {\bibfnamefont {N.}~\bibnamefont {L{\"u}tkenhaus}},\ and\
  \bibinfo {author} {\bibfnamefont {J.}~\bibnamefont {Preskill}},\ }\bibfield
  {title} {\bibinfo {title} {Security of quantum key distribution with
  imperfect devices},\ }\href {https://doi.org/10.26421/QIC4.5-1} {\bibfield
  {journal} {\bibinfo  {journal} {Quantum Information and Computation}\
  }\textbf {\bibinfo {volume} {4}},\ \bibinfo {pages} {325} (\bibinfo {year}
  {2004})}\BibitemShut {NoStop}%
\bibitem [{\citenamefont {Morrison}\ \emph {et~al.}(2023)\citenamefont
  {Morrison}, \citenamefont {Pousa}, \citenamefont {Graffitti}, \citenamefont
  {Koong}, \citenamefont {Barrow}, \citenamefont {Stoltz}, \citenamefont
  {Bouwmeester}, \citenamefont {Jeffers}, \citenamefont {Oi}, \citenamefont
  {Gerardot},\ and\ \citenamefont {Fedrizzi}}]{Morrison2023}%
  \BibitemOpen
  \bibfield  {author} {\bibinfo {author} {\bibfnamefont {C.~L.}\ \bibnamefont
  {Morrison}}, \bibinfo {author} {\bibfnamefont {R.~G.}\ \bibnamefont {Pousa}},
  \bibinfo {author} {\bibfnamefont {F.}~\bibnamefont {Graffitti}}, \bibinfo
  {author} {\bibfnamefont {Z.~X.}\ \bibnamefont {Koong}}, \bibinfo {author}
  {\bibfnamefont {P.}~\bibnamefont {Barrow}}, \bibinfo {author} {\bibfnamefont
  {N.~G.}\ \bibnamefont {Stoltz}}, \bibinfo {author} {\bibfnamefont
  {D.}~\bibnamefont {Bouwmeester}}, \bibinfo {author} {\bibfnamefont
  {J.}~\bibnamefont {Jeffers}}, \bibinfo {author} {\bibfnamefont {D.~K.~L.}\
  \bibnamefont {Oi}}, \bibinfo {author} {\bibfnamefont {B.~D.}\ \bibnamefont
  {Gerardot}},\ and\ \bibinfo {author} {\bibfnamefont {A.}~\bibnamefont
  {Fedrizzi}},\ }\bibfield  {title} {\bibinfo {title} {Single-emitter quantum
  key distribution over 175 km of fibre with optimised finite key rates},\
  }\href {https://doi.org/10.1038/s41467-023-39219-5} {\bibfield  {journal}
  {\bibinfo  {journal} {Nature Communications}\ }\textbf {\bibinfo {volume}
  {14}},\ \bibinfo {pages} {3573} (\bibinfo {year} {2023})}\BibitemShut
  {NoStop}%
\bibitem [{\citenamefont {Waks}\ \emph {et~al.}(2002)\citenamefont {Waks},
  \citenamefont {Santori},\ and\ \citenamefont {Yamamoto}}]{Waks2002Security}%
  \BibitemOpen
  \bibfield  {author} {\bibinfo {author} {\bibfnamefont {E.}~\bibnamefont
  {Waks}}, \bibinfo {author} {\bibfnamefont {C.}~\bibnamefont {Santori}},\ and\
  \bibinfo {author} {\bibfnamefont {Y.}~\bibnamefont {Yamamoto}},\ }\bibfield
  {title} {\bibinfo {title} {Security aspects of quantum key distribution with
  sub-poisson light},\ }\href {https://doi.org/10.1103/PhysRevA.66.042315}
  {\bibfield  {journal} {\bibinfo  {journal} {Physical Review A}\ }\textbf
  {\bibinfo {volume} {66}},\ \bibinfo {pages} {042315} (\bibinfo {year}
  {2002})}\BibitemShut {NoStop}%
\bibitem [{\citenamefont {Beaudry}\ \emph {et~al.}(2008)\citenamefont
  {Beaudry}, \citenamefont {Moroder},\ and\ \citenamefont
  {L{\"u}tkenhaus}}]{Beaudry2008}%
  \BibitemOpen
  \bibfield  {author} {\bibinfo {author} {\bibfnamefont {N.~J.}\ \bibnamefont
  {Beaudry}}, \bibinfo {author} {\bibfnamefont {T.}~\bibnamefont {Moroder}},\
  and\ \bibinfo {author} {\bibfnamefont {N.}~\bibnamefont {L{\"u}tkenhaus}},\
  }\bibfield  {title} {\bibinfo {title} {Squashing models for optical
  measurements in quantum communication},\ }\href
  {https://doi.org/10.1103/PhysRevLett.101.093601} {\bibfield  {journal}
  {\bibinfo  {journal} {Physical Review Letters}\ }\textbf {\bibinfo {volume}
  {101}},\ \bibinfo {pages} {093601} (\bibinfo {year} {2008})}\BibitemShut
  {NoStop}%
\bibitem [{\citenamefont {Tsurumaru}\ and\ \citenamefont
  {Tamaki}(2008)}]{Tsurumaru2008}%
  \BibitemOpen
  \bibfield  {author} {\bibinfo {author} {\bibfnamefont {T.}~\bibnamefont
  {Tsurumaru}}\ and\ \bibinfo {author} {\bibfnamefont {K.}~\bibnamefont
  {Tamaki}},\ }\bibfield  {title} {\bibinfo {title} {Security proof for
  quantum-key-distribution systems with threshold detectors},\ }\href
  {https://doi.org/10.1103/PhysRevA.78.032302} {\bibfield  {journal} {\bibinfo
  {journal} {Physical Review A}\ }\textbf {\bibinfo {volume} {78}},\ \bibinfo
  {pages} {032302} (\bibinfo {year} {2008})}\BibitemShut {NoStop}%
\bibitem [{\citenamefont {Kawakami}\ \emph {et~al.}(2025)\citenamefont
  {Kawakami}, \citenamefont {Taniguchi}, \citenamefont {Tonomura},
  \citenamefont {Takasugi},\ and\ \citenamefont {Azuma}}]{Kawakami2025}%
  \BibitemOpen
  \bibfield  {author} {\bibinfo {author} {\bibfnamefont {S.}~\bibnamefont
  {Kawakami}}, \bibinfo {author} {\bibfnamefont {A.}~\bibnamefont {Taniguchi}},
  \bibinfo {author} {\bibfnamefont {Y.}~\bibnamefont {Tonomura}}, \bibinfo
  {author} {\bibfnamefont {K.}~\bibnamefont {Takasugi}},\ and\ \bibinfo
  {author} {\bibfnamefont {K.}~\bibnamefont {Azuma}},\ }\bibfield  {title}
  {\bibinfo {title} {Security of the {BB84} protocol with passive biased basis
  choice by the receiver},\ }\href {https://doi.org/10.1103/2pzb-ssrs}
  {\bibfield  {journal} {\bibinfo  {journal} {Physical Review Applied}\
  }\textbf {\bibinfo {volume} {24}},\ \bibinfo {pages} {054070} (\bibinfo
  {year} {2025})}\BibitemShut {NoStop}%
\bibitem [{\citenamefont {Zambra}\ \emph {et~al.}(2005)\citenamefont {Zambra},
  \citenamefont {Andreoni}, \citenamefont {Bondani}, \citenamefont {Gramegna},
  \citenamefont {Genovese}, \citenamefont {Brida}, \citenamefont {Rossi},\ and\
  \citenamefont {Paris}}]{Zambra2005}%
  \BibitemOpen
  \bibfield  {author} {\bibinfo {author} {\bibfnamefont {G.}~\bibnamefont
  {Zambra}}, \bibinfo {author} {\bibfnamefont {A.}~\bibnamefont {Andreoni}},
  \bibinfo {author} {\bibfnamefont {M.}~\bibnamefont {Bondani}}, \bibinfo
  {author} {\bibfnamefont {M.}~\bibnamefont {Gramegna}}, \bibinfo {author}
  {\bibfnamefont {M.}~\bibnamefont {Genovese}}, \bibinfo {author}
  {\bibfnamefont {G.}~\bibnamefont {Brida}}, \bibinfo {author} {\bibfnamefont
  {A.}~\bibnamefont {Rossi}},\ and\ \bibinfo {author} {\bibfnamefont
  {M.~G.~A.}\ \bibnamefont {Paris}},\ }\bibfield  {title} {\bibinfo {title}
  {Experimental reconstruction of photon statistics without photon counting},\
  }\href {https://doi.org/10.1103/PhysRevLett.95.063602} {\bibfield  {journal}
  {\bibinfo  {journal} {Physical Review Letters}\ }\textbf {\bibinfo {volume}
  {95}},\ \bibinfo {pages} {063602} (\bibinfo {year} {2005})}\BibitemShut
  {NoStop}%
\bibitem [{\citenamefont {Bulmer}\ \emph {et~al.}(2022)\citenamefont {Bulmer},
  \citenamefont {Paesani}, \citenamefont {Chadwick},\ and\ \citenamefont
  {Quesada}}]{Bulmer2022}%
  \BibitemOpen
  \bibfield  {author} {\bibinfo {author} {\bibfnamefont {J.~F.~F.}\
  \bibnamefont {Bulmer}}, \bibinfo {author} {\bibfnamefont {S.}~\bibnamefont
  {Paesani}}, \bibinfo {author} {\bibfnamefont {R.~S.}\ \bibnamefont
  {Chadwick}},\ and\ \bibinfo {author} {\bibfnamefont {N.}~\bibnamefont
  {Quesada}},\ }\bibfield  {title} {\bibinfo {title} {Threshold detection
  statistics of bosonic states},\ }\href
  {https://doi.org/10.1103/PhysRevA.106.043712} {\bibfield  {journal} {\bibinfo
   {journal} {Physical Review A}\ }\textbf {\bibinfo {volume} {106}},\ \bibinfo
  {pages} {043712} (\bibinfo {year} {2022})}\BibitemShut {NoStop}%
\bibitem [{\citenamefont {Brougham}\ and\ \citenamefont
  {Barnett}(2012)}]{Brougham2012}%
  \BibitemOpen
  \bibfield  {author} {\bibinfo {author} {\bibfnamefont {T.}~\bibnamefont
  {Brougham}}\ and\ \bibinfo {author} {\bibfnamefont {S.~M.}\ \bibnamefont
  {Barnett}},\ }\bibfield  {title} {\bibinfo {title} {Information communicated
  by entangled photon pairs},\ }\href
  {https://doi.org/10.1103/PhysRevA.85.032322} {\bibfield  {journal} {\bibinfo
  {journal} {Physical Review A}\ }\textbf {\bibinfo {volume} {85}},\ \bibinfo
  {pages} {032322} (\bibinfo {year} {2012})}\BibitemShut {NoStop}%
\bibitem [{\citenamefont {Kupko}\ \emph {et~al.}(2020)\citenamefont {Kupko},
  \citenamefont {von Helversen}, \citenamefont {Rickert}, \citenamefont
  {Schulze}, \citenamefont {Strittmatter}, \citenamefont {Gschrey},
  \citenamefont {Rodt}, \citenamefont {Reitzenstein},\ and\ \citenamefont
  {Heindel}}]{Kupko2020}%
  \BibitemOpen
  \bibfield  {author} {\bibinfo {author} {\bibfnamefont {T.}~\bibnamefont
  {Kupko}}, \bibinfo {author} {\bibfnamefont {M.}~\bibnamefont {von
  Helversen}}, \bibinfo {author} {\bibfnamefont {L.}~\bibnamefont {Rickert}},
  \bibinfo {author} {\bibfnamefont {J.-H.}\ \bibnamefont {Schulze}}, \bibinfo
  {author} {\bibfnamefont {A.}~\bibnamefont {Strittmatter}}, \bibinfo {author}
  {\bibfnamefont {M.}~\bibnamefont {Gschrey}}, \bibinfo {author} {\bibfnamefont
  {S.}~\bibnamefont {Rodt}}, \bibinfo {author} {\bibfnamefont {S.}~\bibnamefont
  {Reitzenstein}},\ and\ \bibinfo {author} {\bibfnamefont {T.}~\bibnamefont
  {Heindel}},\ }\bibfield  {title} {\bibinfo {title} {Tools for the performance
  optimization of single-photon quantum key distribution},\ }\href
  {https://doi.org/10.1038/s41534-020-0262-8} {\bibfield  {journal} {\bibinfo
  {journal} {npj Quantum Information}\ }\textbf {\bibinfo {volume} {6}},\
  \bibinfo {pages} {29} (\bibinfo {year} {2020})}\BibitemShut {NoStop}%
\bibitem [{\citenamefont {Koong}\ \emph {et~al.}(2019)\citenamefont {Koong},
  \citenamefont {Scerri}, \citenamefont {Rambach}, \citenamefont {Santana},
  \citenamefont {Park}, \citenamefont {Song}, \citenamefont {Gauger},\ and\
  \citenamefont {Gerardot}}]{Koong2019}%
  \BibitemOpen
  \bibfield  {author} {\bibinfo {author} {\bibfnamefont {Z.-X.}\ \bibnamefont
  {Koong}}, \bibinfo {author} {\bibfnamefont {D.}~\bibnamefont {Scerri}},
  \bibinfo {author} {\bibfnamefont {M.}~\bibnamefont {Rambach}}, \bibinfo
  {author} {\bibfnamefont {T.~S.}\ \bibnamefont {Santana}}, \bibinfo {author}
  {\bibfnamefont {S.-I.}\ \bibnamefont {Park}}, \bibinfo {author}
  {\bibfnamefont {J.}~\bibnamefont {Song}}, \bibinfo {author} {\bibfnamefont
  {E.~M.}\ \bibnamefont {Gauger}},\ and\ \bibinfo {author} {\bibfnamefont
  {B.~D.}\ \bibnamefont {Gerardot}},\ }\bibfield  {title} {\bibinfo {title}
  {Fundamental limits to coherent photon generation with solid-state atomlike
  transitions},\ }\href {https://doi.org/10.1103/PhysRevLett.123.167402}
  {\bibfield  {journal} {\bibinfo  {journal} {Physical Review Letters}\
  }\textbf {\bibinfo {volume} {123}},\ \bibinfo {pages} {167402} (\bibinfo
  {year} {2019})}\BibitemShut {NoStop}%
\end{thebibliography}%

\end{document}